%% file: main.tex
\documentclass[trackchanges,twocolumn,twocolappendix]{aastex701}

\pdfoutput=1
\usepackage{amsmath,amstext}
\usepackage[T1]{fontenc}
\usepackage{times}
\usepackage[figure,figure*]{hypcap}
\usepackage{natbib}
\usepackage{hyperref}
\usepackage{xspace}
\usepackage{booktabs}
\usepackage{graphicx}
\usepackage{multirow}
\usepackage[encapsulated]{CJK}
\usepackage[caption=false]{subfig}

\newcommand{\eazy}{\textsc{EA$z$Y}\xspace}
\newcommand{\pros}{\textsc{Prospector}\xspace}
\newcommand{\dynesty}{\textsc{dynesty}\xspace}

\newcommand{\chg}{}
\newcommand{\lgmstar}{log(M$_{\star}$/M$_{\odot}$)}
\newcommand{\pysersic}{\textsc{pysersic}\xspace}
\newcommand{\msaexp}{\textsc{msaexp}\xspace}
\newcommand{\nickname}{``The Bazaar''\xspace}
\newcommand{\jwst}{\textsc{jwst}\xspace}
\graphicspath{{./}{figures/}}

\begin{document}

\title{GLIMPSE-\textit{D}: Both internal and environmental processes form the ``Bazaar'' Proto-BCG at $z=3.74$}

\author[0000-0002-9651-5716]{Richard Pan}
\affiliation{Department of Physics \& Astronomy, Tufts University, Medford, MA 02155, USA}
\email[show]{richard.pan@tufts.edu}
\correspondingauthor{Richard Pan}

\input{coauthors}

\begin{abstract}
Brightest cluster galaxies (BCGs) are thought to form most of their stars at $z>3$ in separate, gas-rich progenitors that later merge, yet few observations capture this short phase. We present \nickname, a serendipitously discovered progenitor BCG at $z=3.74$ behind the cluster Abell~S1063, observed with GLIMPSE NIRCam imaging and GLIMPSE-\textit{D} NIRSpec spectroscopy. Five galaxies lie within $\approx4''$ ($\approx30$\,kpc), and the three spectroscopically confirmed neighbors of the central galaxy lie well within the escape velocity of its halo. \pros SED modeling gives a total stellar mass of $\log M_\star/M_\odot=11.18^{+0.19}_{-0.15}$ and a halo mass of $\log M_{\rm h}/M_\odot\gtrsim12.4$, on the median track of simulated progenitor BCGs. Each member shows a different process. GLIMPSE-12654 is a compact, dusty galaxy has recently quenched from the inside out, with AGN-like line ratios and tentative redshifted Na\,\textsc{i}\,D absorption that may trace inflowing gas. GLIMPSE-12657 is a merging, gas-rich neighbor hosts a broad-line AGN with $\log M_{\rm BH}/M_\odot=7.26\pm0.06$, on the local scaling relations, and broad, blueshifted He\,\textsc{i}\,$\lambda10830$ emission and tentative absorption. GLIMPSE-12645 is a low-mass satellite with a possible tidal tail is being stripped, GLIMPSE-12656 is another low-mass satellite that is quenched, and gas 4.8\,kpc from the central galaxy, GLIMPSE-12658, shows line ratios typical of shocks, which may trace a hot halo. Such short-lived phases are unlikely to coincide by chance. Instead, the compact merger synchronizes them and causally connects the internal quenching of the massive members with the environmental quenching of the low-mass satellites, within a single halo only $\approx1.7$\,Gyr after the Big Bang.
\end{abstract}


\section{Introduction}\label{sec:intro}

Brightest cluster galaxies (BCGs) are, as their name says, the brightest galaxies in galaxy clusters, and they are also some of the most massive galaxies in the local Universe \citep{lin_k-band_2004, lauer_brightest_2014}. Each one sits at the bottom of the potential of a galaxy cluster, and locally most are giant, red ellipticals with extended stellar envelopes that blend into the intracluster light (ICL, \citealt{kluge_structure_2020}). Their properties also track those of the clusters that host them \citep{dressler_evolution_1984, lin_k-band_2004, coziol_dynamical_2009, lauer_brightest_2014, ebeling_extreme_2021}. More massive clusters host more luminous and more massive BCGs \citep{lin_k-band_2004, lauer_brightest_2014}, and how far a BCG sits from the cluster center, in position and in velocity, reflects how dynamically relaxed its cluster is \citep{coziol_dynamical_2009, lauer_brightest_2014}. These clusters are the largest gravitationally bound structures in the Universe and sit at the nodes of the cosmic web, where filaments meet, so they are the densest environments a galaxy can live in. Gas falling into their deep potential wells is shock-heated to $10^{7}-10^{8}$\,K and fills the space between the galaxies as a hot intracluster medium (ICM) that shines in X-rays \citep{sarazinXrayEmissionClusters1986}. Because a BCG grows together with its cluster, BCGs are a direct record of how the most massive halos, and the galaxies in them, were assembled.

The growth of galaxies is set by the rate at which they assemble their stellar mass and subsequently regulated by the internal and external processes that remove and/or heat their molecular gas. The important internal processes that act within a galaxy are active galactic nuclei (AGN) feedback and supernova feedback which heat and/or expel gas \citep{fabianObservationalEvidenceActive2012, somervillePhysicalModelsGalaxy2015}. The important environmental processes, which are typically more efficient in dense cluster environments, are ram-pressure stripping, starvation, harassment, tidal interactions and mergers that destabilize disks, and gravitational heating of the halo gas \citep{gunnInfallMatterClusters1972, faroukiComputerSimulationsEnvironmental1981, mooreGalaxyHarassmentEvolution1996, baloghBimodalGalaxyColor2004, pengStrangulationPrimaryMechanism2015, albertsClustersProtoClustersInfrared2022, khochfarAddingEnvironmentalGas2008, birnboimBurstingQuenchingMassive2007}. The hot ICM can strip the cold gas of an infalling galaxy (ram-pressure stripping, \citealt{boselliRamPressureStripping2022, steinhauserSimulationsRampressureStripping2016, corteseDawesReview92021}) or keep new cold gas from reaching it (starvation, \citealt{crowlStellarPopulationsStripped2008, muzzinPhaseSpaceStellar2014, boselliOriginFaintendRed2014}). Interactions work differently. Fly-bys and mergers destabilize disks, drive gas inward, and trigger central starbursts that use up the cold gas quickly \citep{mooreGalaxyHarassmentEvolution1996, mihosGasdynamicsStarburstsMajor1996, hopkinsCosmologicalFrameworkCoEvolution2008, rodriguezmonteroMergersStarburstsQuenching2019}. Due to these environmental processes, galaxies in clusters typically form more of their stars earlier and have their star formation decline more rapidly than field galaxies \citep{steidelSpectroscopicIdentificationProtocluster2005, hatchHensuremathalphaEmittersZensuremathsim2011,albertsClustersProtoClustersInfrared2022, mcconachie2022, kuboMassiveQuiescentGalaxy2021}. This decline in star formation, also known as quenching, depends on both the mass of a galaxy (internal) and the density of its surroundings (environmental, \citealt{pengMassEnvironmentDrivers2010, kauffmannEnvironmentalDependenceRelations2004}). 

These environmental effects are well observed at $z<2$ \citep{wetzelGalaxyEvolutionGroups2012, muzzinPhaseSpaceStellar2014, kawinwanichakijEffectLocalEnvironment2017, papovichEffectsEnvironmentEvolution2018, vanderburgGOGREENSurveyDeep2020, mcnabGOGREENSurveyTransition2021}, but their impact at $z>2$, where the cluster is still actively building up the bulk of its mass and is not yet virialized, remains an open question \citep{panUNCOVERMegaScienceNo2025}. Some protoclusters at $z\approx2-3.5$ show signs of them, from ram-pressure stripping caught in action to excesses of massive quiescent galaxies \citep{xuRampressureStrippingCaught2025, itoCOSMOS2020DiscoveryProtocluster2023, mcconachieMAGAZ3NEEvidenceGalactic2025}, while others show no clear sign of environmental quenching \citep{panUNCOVERMegaScienceNo2025, edwardStellarMassFunction2024, forrestEnvironmentalEffectsStellar2024, albertsClustersProtoClustersInfrared2022}. Yet most of these studies treat the entire protocluster, which spans tens of comoving Mpc \citep{overzierRealmGalaxyProtoclusters2016a}, as a single data point. Averaging over that volume mixes galaxies in dense cores with those in the outskirts diluting any potential effect that is unique to central overdensity. 

The cores of protoclusters, where the proto-BCG assembles, are far denser than the outskirts and the field. Simulations show that the environment within such a dense proto-BCG is already developing at this epoch. Halos of $\sim10^{12}-10^{13}\,M_\odot$ shock-heat the gas that falls into them, but at $z\gtrsim2$, cold, dense streams can still cut through the hot atmosphere and feed the central galaxy \citep{dekelGalaxyBimodalityDue2006, dekelColdStreamsEarly2009}. In the Magneticum simulations, roughly half of the gas within the virial radius of $z\approx4.2$ protoclusters is already at $\approx1$\,keV \citep{remus_young_2023}, so a hot halo could start to quench galaxies long before a virialized ICM forms. Along the way, stars are stripped from the progenitors which builds the ICL, and in the TNG-Cluster and Manhattan Suite simulations the formation of the stars that end up in the ICL of a protocluster peaks at $3<z<4$ \citep{werner_intracluster_2026}. Star formation, mergers, and AGN activity inside the galaxies release energy that can heat the shared halo, and the heated halo in turn decides which galaxies keep their gas, which feeds back on how they grow. In this way, internal and environmental processes are not treated as separate channels and studied one population at a time, but instead interwoven in the formation of a BCG.

Yet, a BCG is not always built up as a single galaxy. Naively, one might expect the most massive galaxies at $z>3$ to become the most massive galaxies at $z\sim0$, but simulations show that this is usually not the case \citep{remusRelightCandleWhat2025, baxter_what_2026}. Instead, much of the stellar mass of a present-day BCG forms ex-situ, in separate progenitors, and is assembled onto the central galaxy later through mergers \citep{deluciaHierarchicalFormationBrightest2007}. Simulations predict that protoclusters form most of their present-day stellar mass at $z\sim1.5-5.0$ in a phase of rapid star formation \citep{chiangGalaxyProtoclustersDrivers2017}, while the progenitors of their central galaxies are still forming stars at $z>3$ \citep{contini_semi-analytic_2016, gottschewski_star-forming_2026} and assemble from several progenitors \citep{deluciaFormationHistoryElliptical2006}. The high-redshift progenitors of BCGs, hereafter proto-BCGs, are therefore not single massive, quiescent galaxies but instead a group of separate, mostly star-forming galaxies that share one halo and have yet to merge. While they formed the bulk of their stars early ($z>3$), most of them first quench only around cosmic noon ($z\sim2$, \citealt{albertsClustersProtoClustersInfrared2022, overzierRealmGalaxyProtoclusters2016a}). In TNG-Cluster, BCGs first quench at $z\approx1.7$ \citep{gottschewski_star-forming_2026}, yet some observed protoclusters already host many quiescent galaxies at $z\approx3.4$ \citep{mcconachie2022}. 

Observations have caught proto-BCGs at both epochs. At cosmic noon ($z\sim2$), they are central galaxies that have already built up much of their stellar mass and are predicted to keep merging with lower-mass neighbors \citep{webb2015a, coogan2023, trudeau_euclid_2026}. At $z>3$, known proto-BCG cores were found through their most luminous members, such as dusty submillimeter galaxies \citep{casey2016}, as in SPT2349$-$56 at $z=4.3$ and the Distant Red Core at $z=4.0$, which each contain at least ten gas-rich, dusty starbursts predicted to merge into a single BCG \citep{miller_massive_2018, oteo_extreme_2018}. Other cores were identified by their ultra-massive galaxies, as in the two MAGAZ3NE protoclusters at $z\approx3.37$, built around a quiescent and a post-starburst ultra-massive galaxy \citep{mcconachie2022}. These $z>3$ cores are the most extreme examples, and they are likely too rare and too massive to be the ancestors of ``typical'' $z\sim2$ proto-BCGs or $z\sim1$ galaxy clusters \citep{van_der_burg_census_2014, long_emergence_2020}. These examples only trace overdensities of massive (\lgmstar$>10$) galaxies and therefore only trace the internal processes that regulate them. Yet the effect of the environment, and how it works together with the internal processes, would show up in the low-mass neighbors of these galaxies, which these searches often miss.

This raises the main question of this paper. What internal and external processes regulate the growth of a proto-BCG while it assembles, and do they act on each galaxy separately, or are they linked? Answering it requires catching a proto-BCG before its progenitors merge, while each galaxy can still be resolved but the galaxies are already close enough to interact with one another and with their surrounding environment. It also requires analyzing their stellar population properties, emission- and absorption-line properties, and morphologies. Such analysis is needed to understand their star formation histories (SFH), chemical abundances, radial velocities, black-hole properties, and sizes to track how each galaxy individually evolves and how they may be synchronized with one another.

Catching proto-BCGs in this phase has traditionally been hard. Photometric redshifts are rarely precise enough to tie each galaxy to the same structure, since at $z\approx4$ an uncertainty of $\sigma_z\approx0.1$ already corresponds to $\approx6000$\,km\,s$^{-1}$, an order of magnitude more than the velocity spread of a single core, and confirming each member spectroscopically is expensive. The GLIMPSE and GLIMPSE-\textit{D} surveys offer a way around this. The deep lensed GLIMPSE NIRCam imaging reaches $\sim31$\,AB in F444W \citep{atekJWSTsGLIMPSEOverview2025}, deep enough to find candidate members down to $\log M_\star/M_\odot\approx9.0$ at $z\sim3-4$ and GLIMPSE-\textit{D} NIRSpec spectroscopy \citep{fujimotoGLIMPSEDExoticBalmerJump2025} confirms their redshifts and provides spectral diagnostics of their stellar populations. This allows us to analyze every member of a compact core and not only its brightest galaxies. With deep imaging, deep spectroscopy, and a little bit of luck, a proto-BCG can be caught while its members are still separate.

In this paper, we present a serendipitously discovered proto-BCG at $z=3.74$ in the Abell~S1063 lensing field, which we nickname \nickname. Five galaxies sit within $\approx4''$ ($\approx30$\,kpc), and three of them were filler targets in a NIRSpec program designed to follow up a single Pop~III candidate. The system is a bazaar, with a different evolutionary process at work in nearly every member. And it \textit{is} bizarre, because these processes may be causally connected, given how close together the members sit. The merger of five galaxies in such a small volume can set them all in motion, so we can follow internal and environmental quenching side by side inside one halo. Because the most massive galaxies at $z>3$ do not always become BCGs, we identify GLIMPSE-12658 as the central proto-BCG through its environment as well as its mass. Four galaxies lie within 30\,kpc of it, and together the system matches the median progenitor BCG at $z\approx3.7$ in TNG-Cluster in stellar mass and SFR \citep{gottschewski_star-forming_2026}.

The paper is structured as follows. We first describe the data and how the five members were selected in Section~\ref{sec:methods}. We then describe the line fitting and SED modeling and the results for each member, and establish \nickname as a proto-BCG from its stellar and halo mass, which we compare with observed and simulated progenitor BCGs, and from the projected phase space of its members in Section~\ref{sec:analysis}. Then in Section~\ref{sec:discussion}, we go through what each member tells us and how their processes are causally connected, and in Section~\ref{sec:summary} we summarize our results and discuss how to find and study more systems like it. We adopt the WMAP9 cosmology \citep{hinshawNineyearWilkinsonMicrowave2013} with $H_0=69.32~{\rm km~s^{-1}~Mpc^{-1}}$, $\Omega_M=0.2865$, and $\Omega_\Lambda=0.7135$, use AB magnitudes, and assume a Chabrier \citep{chabrierGalacticStellarSubstellar2003} initial mass function.

\begin{figure*}[!ht]
    \centering
    \includegraphics[width=\linewidth]{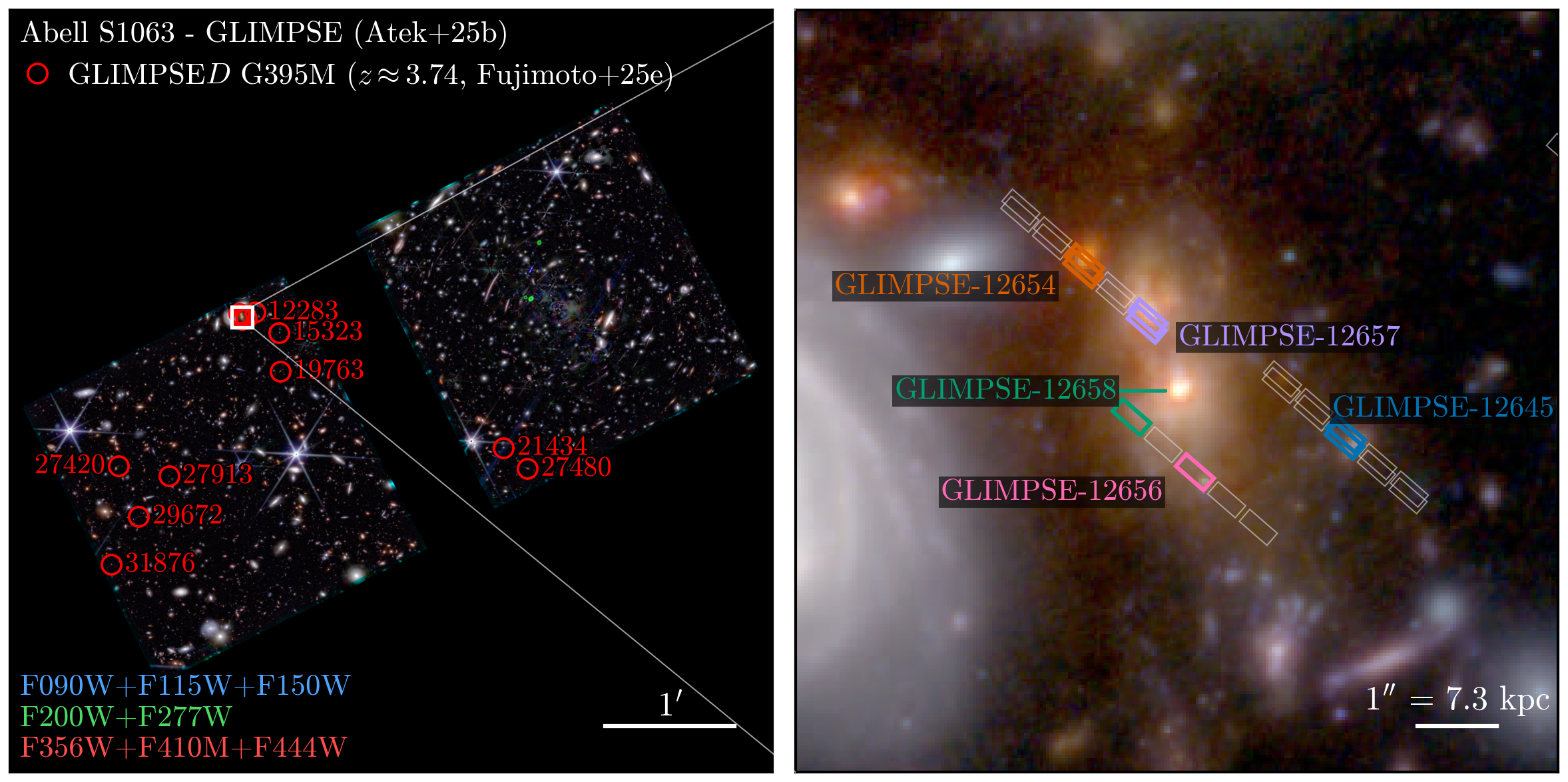}
    \caption{The left panel shows the NIRCam RGB composite of Abell~S1063 from GLIMPSE \citep{atekJWSTsGLIMPSEOverview2025}, with the BCG and bright cluster members subtracted (blue for F090W+F115W+F150W, green for F200W+F277W, and red for F356W+F410M+F444W). Red circles mark the 14 members at $z\approx3.74$ with GLIMPSE-\textit{D} G395M spectroscopy \citep{fujimotoGLIMPSEDExoticBalmerJump2025}, five in \nickname and nine outside it. We show the 2D and 1D extractions for all 14 members around $z=3.74$ in Appendix~\ref{app:A}. The right panel shows \nickname with the GLIMPSE-\textit{D} MSA shutters. Each member's shutter is drawn in its color, GLIMPSE-12645 (blue), 12654 (orange), 12656 (pink), 12657 (purple), and 12658 (green), and all other shutters are grey. The system spans only $\sim4''$ ($\sim30$\,kpc in the image plane), likely indicating on-going and future mergers of neighbors.}
    \label{fig:rgb}
\end{figure*}

\section{Data and Methods} \label{sec:methods}
\subsection{Imaging and Photometry}\label{subsec:phot}
We use \jwst's GLIMPSE Survey observations of the Abell~S1063 cluster (\jwst-GO-\#3293, PIs H.~Atek \& J.~Chisholm, \citealt{atekJWSTsGLIMPSEOverview2025}) which took \jwst/NIRCam photometry in F090W, F115W, F150W, F200W, F277W, F356W, F410M, F444W, and F480M, reaching depths of $\sim31$\,AB in F444W with magnification boosts from the foreground cluster. We add archival HST/ACS imaging in F606W and F814W from the Hubble Frontier Fields (HFF, \citealt{lotzFrontierFieldsSurvey2017}) and BUFFALO \citep{steinhardtBUFFALOHSTSurvey2020} surveys. We detect sources on an inverse-variance-weighted F277W+F356W+F444W stack. Bright cluster galaxies are modeled and subtracted, the images are PSF-matched to F480M, our reddest filter, with empirical PSF kernels, and we measure photometry in circular apertures of diameter $D=0.1''$, $0.2''$, $0.3''$, $0.4''$, $0.7''$, and $1.4''$. \citet{atekJWSTsGLIMPSEOverview2025} describe the survey design and data reduction.

\subsection{Proto-BCG and Member Identification}\label{subsec:sample}
We first identified an overdensity of galaxies with \eazy photometric redshifts of $z_{\rm phot}\approx3.5-3.7$ and strong Balmer breaks between F150W and F200W, all with reliable photometry (\texttt{USE\_PHOT=1}, \citealt{atekJWSTsGLIMPSEOverview2025}), in the GLIMPSE photometric catalog. Across the footprint, these galaxies cluster around GLIMPSE-12658 (Figure~\ref{fig:rgb}). Within this region, GLIMPSE-12654 and GLIMPSE-12656 were initially selected as quiescent from their \eazy rest-frame $U-V$ and $V-J$ colors, which separate quiescent from star-forming galaxies \citep{whitakerNEWFIRMMediumbandSurvey2011, belliMOSFIRESpectroscopyQuiescent2019}, and the disturbed morphologies of GLIMPSE-12645 and GLIMPSE-12657, a possible tidal tail and three star-forming clumps, suggested that the galaxies are interacting. With all five galaxies within $4''$ of one another, this made the system a compelling candidate for spectroscopic follow-up.

The filler targets of the GLIMPSE-\textit{D} masks were selected for their high photometric redshifts and red colors (Section~\ref{subsec:spec_redux}). Three members of \nickname, GLIMPSE-12645, 12654, and 12656, were among them, as were nine other galaxies across the rest of the footprint (Fig.~\ref{fig:rgb}). GLIMPSE-12657 and GLIMPSE-12658 were not targeted, but fall in off-center shutters of the slitlets of GLIMPSE-12654 and GLIMPSE-12656, respectively.

We use three samples in this paper. \nickname itself consists of these five galaxies, which span $4''$ ($\approx30$\,kpc, proper, in the image plane) and all lie within 17\,kpc of GLIMPSE-12658 which is the brightest member of the system. We focus our analysis of the proto-BCG system to these five galaxies. The spectroscopic sample adds the nine other galaxies with GLIMPSE-\textit{D} G395M redshifts within $|z-3.74|<0.03$, for 14 in total (Table~\ref{tab:others}, Appendix~\ref{app:A}). They lie 47\,kpc to 1.1\,Mpc from GLIMPSE-12658 (up to $2.5'$, or $\approx5$ comoving Mpc), and we use them to trace the structure around the core (Section~\ref{sec:phasespace}).  Finally, 30 photometric candidates at $|z_{\rm phot}-3.74|<0.25$ lie within 300\,kpc of GLIMPSE-12658, ten of them within 50\,kpc (Appendix~\ref{app:A}, Figure~\ref{fig:field300}). The NIRCam footprint covers only $\approx12$\,arcmin$^2$ ($\approx50$ comoving Mpc$^2$ in the image plane), a small fraction of a protocluster that likely spans tens of comoving Mpc \citep{overzierRealmGalaxyProtoclusters2016a}, so we do not probe the full structure. We do probe its core, but GLIMPSE-12658 lies only $\approx8''$ ($\approx60$\,kpc) from the edge of the footprint, so part of the core and of the 300\,kpc around it falls outside the coverage (Figure~\ref{fig:field300}. The numbers of members and candidates above are lower limits and are mentioned to highlight the possibility for more members within the proto-cluster core. Because the system lies far from the cluster center, the magnification inferred from the v2.1 lens model of \citet{furtak_other_2026} has a small variation of less than 1\% across the five members (Figure~\ref{fig:rgb}) and so we adopt the median magnification of $\mu=1.5$ for all of them. 

\begin{figure*}[!t]
    \centering
    \includegraphics[width=\linewidth]{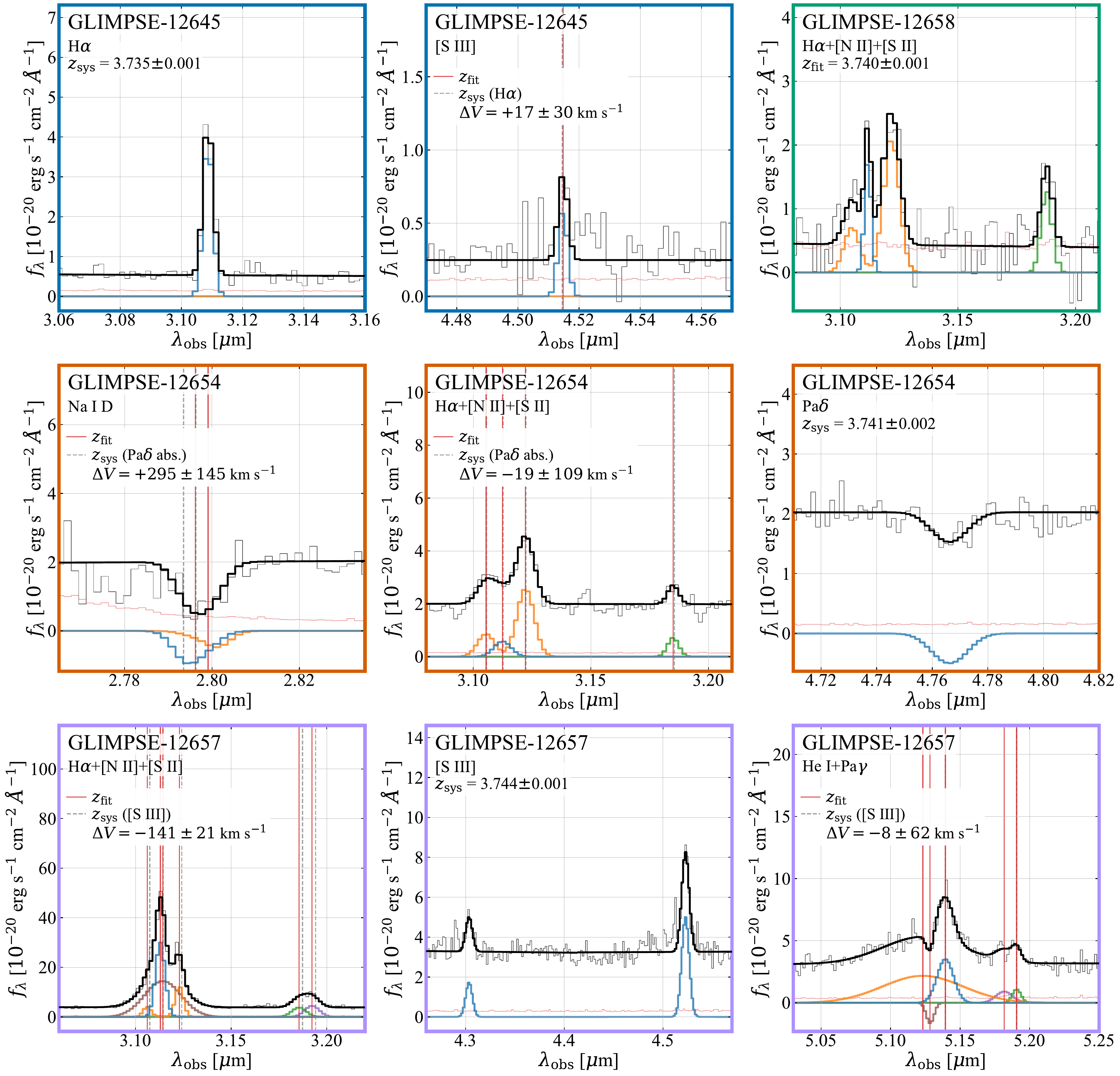}
    \caption{Line fits for GLIMPSE-12645 (blue frame), GLIMPSE-12658 (green), GLIMPSE-12654 (orange), and GLIMPSE-12657 (purple), showing the observed G395M spectrum (grey), uncertainty (red), total model (black), and individual components (colored). The panels of each galaxy are ordered by wavelength, and the absorption components show the flux each absorber removes. Where the lines are offset from the systemic redshift, red solid lines mark the fitted positions and grey dashed lines their expected positions at $z_{\rm sys}$, and $\Delta V$ is the velocity offset of the fit from $z_{\rm sys}$. Within $\approx30$\,kpc, these four galaxies show narrow star-forming H$\alpha$ (GLIMPSE-12645), a broad-line AGN with a broad, blueshifted He\,\textsc{i} wing (GLIMPSE-12657), strong [N\,\textsc{ii}] from shocked or AGN-ionized gas (GLIMPSE-12658 and GLIMPSE-12654), and stellar Pa$\delta$ and redshifted Na\,\textsc{i}\,D absorption in a quenched galaxy (GLIMPSE-12654). Such a range of ionization sources and gas flows is usually assembled from separate galaxy populations, not found in a single system.}
    \label{fig:redshift_lines}
\end{figure*}

\begin{figure*}[!t]
    \centering
    \includegraphics[width=\linewidth]{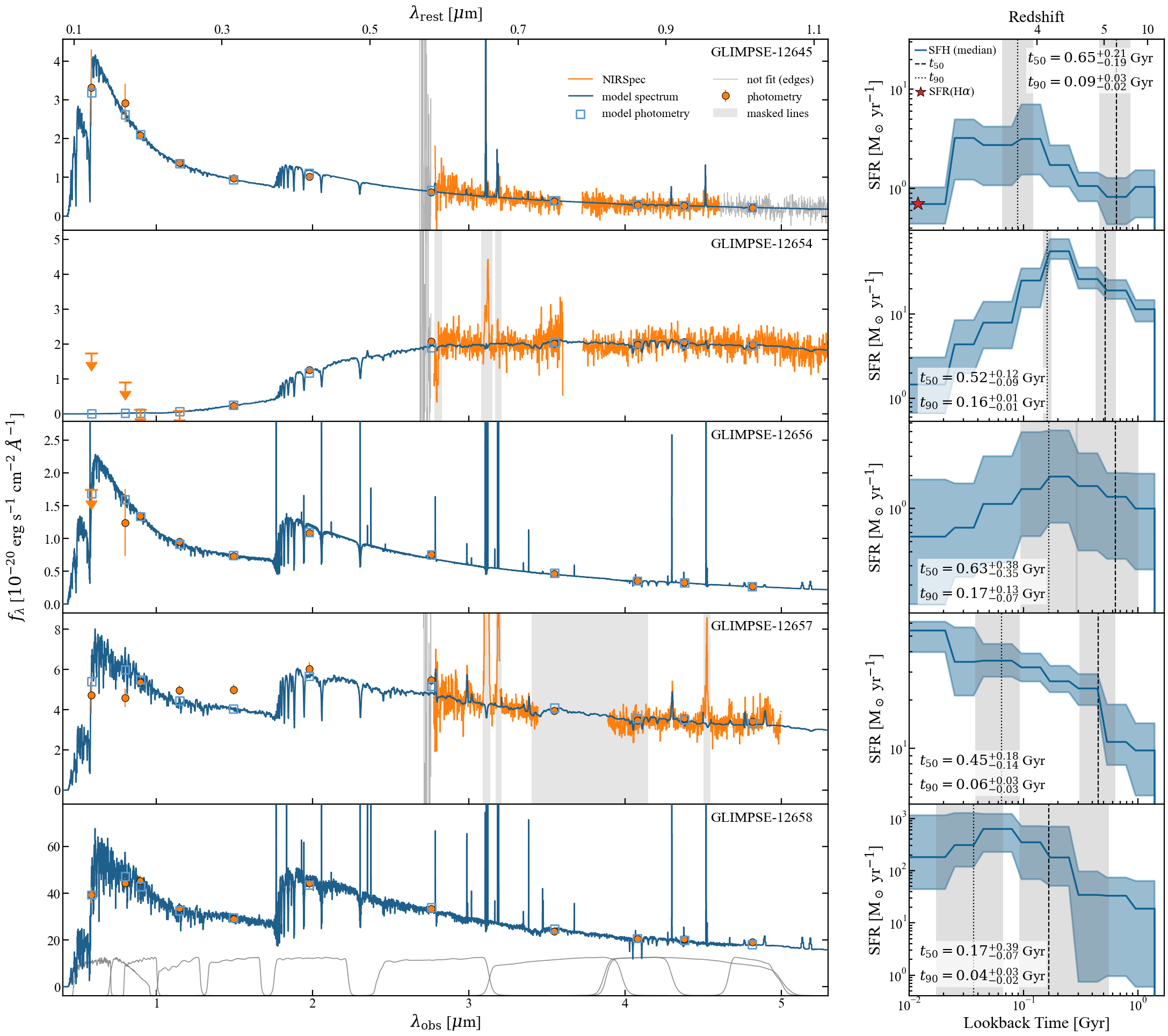}
    \caption{\pros fits for the five members, from top to bottom GLIMPSE-12645, 12654, 12656, 12657, and 12658. The left column shows the observed photometry (orange circles, with arrows for $2\sigma$ upper limits), G395M spectrum (orange), model spectrum (blue), and model photometry (light-blue squares). Grey bands are masked lines, and light grey marks spectral edges left out of the fit. GLIMPSE-12656 and GLIMPSE-12658 are fit to photometry only. The model misses the rest-frame near-UV of GLIMPSE-12657 (F814W to F150W), likely because of its three star-forming clumps (Section~\ref{subsec:prospector}). The filter curves run along the bottom panel. The right column shows non-parametric star formation histories with median and $1\sigma$ uncertainties (blue), with $t_{50}$ (dashed), $t_{90}$ (dotted), and their $1\sigma$ ranges (grey). The red star on the GLIMPSE-12645 panel is its de-lensed H$\alpha$ SFR (not corrected for dust), placed at a lookback time of 12\, Myr.}
    \label{fig:prospfit}
\end{figure*}

\subsection{NIRSpec Spectroscopy}\label{subsec:spec_redux}
The spectra come from the Director's Discretionary Time program GLIMPSE-\textit{D} (PID~9223, PIs S.~Fujimoto \& R.~P.~Naidu, \citealt{fujimotoGLIMPSEDExoticBalmerJump2025}) to follow up the Pop~III galaxy candidate GLIMPSE-16043, with deep \jwst/NIRSpec multi-object spectroscopy using the G395M/F290LP grating and filter ($R\sim1000$) and a three-shutter nod. The members of \nickname were observed in one or both of two shorter configurations, \texttt{glimpse\_01} and \texttt{glimpse\_01b} (33,613\,s each). We reduced the data with \msaexp \citep{brammerMsaexpNIRSpecAnalyis2022} following standard procedures \citep[e.g.,][]{de_graaff_rubies_2025}, subtracted a local background, and extracted the 2D spectra. The entire spectroscopic sample at $z\sim3.7$ is presented in Appendix~\ref{app:A} and listed in Table~\ref{tab:others}. \citet{fujimotoGLIMPSEDExoticBalmerJump2025} give the full details of the setup, reduction, and calibration. For GLIMPSE-12645 and GLIMPSE-12654 we use the profile-weighted 1D extraction of each exposure. GLIMPSE-12657 and GLIMPSE-12658 share slitlets with GLIMPSE-12654 and GLIMPSE-12656, respectively, so a custom reduction extracts their spectra from individual micro-shutters of those slitlets. We scale each exposure to the $D=0.4''$ photometry with a third-order Chebyshev curve, constrained by the bands that the spectrum covers, and stack the exposures with inverse-variance weights. Pixels blueward of 2.76\,$\mu$m are excluded due to their high noise. We show the full 2D and 1D extractions in Appendix~\ref{app:A}.

\section{Analysis} \label{sec:analysis}

\subsection{Emission- and Absorption-Line Fitting}\label{subsec:linefits}
The spectra hold narrow and broad emission components and absorption lines, sometimes all in the same complex. We model each emission line as a Gaussian in velocity on a linear continuum in $f_\lambda$ and simultaneously fitted with other lines within $\pm400$\,\AA\ (rest frame). We model each absorption line with a Gaussian optical depth, $\tau(v)=\tau_0\,e^{-v^2/b^2}$, which attenuates the continuum and any emission lines, $F=F_{\rm int}\,e^{-\tau}$, as the radiative transfer equation requires. For Na\,\textsc{i}\,D, the optical depths of the two lines are fixed at the 2:1 ratio of their oscillator strengths, so saturation follows from $\tau_0$ rather than from an assumed depth ratio. We also test the partial-covering model, $F=F_{\rm int}\,[1-C_f+C_f\,e^{-\tau}]$ \citep{rupke_outflows_2005}, but it is not preferred for any absorber ($\Delta{\rm BIC}=-5.5$ to $-4.2$), so we adopt $C_f=1$. The model is computed in the observed frame on an oversampled grid, convolved with the G395M line-spread function (LSF), and rebinned to the data while conserving flux. For the LSF we take the nominal G395M resolution curve and conservatively multiply the resolving power by 1.6 as has been shown in recent spectroscopic works \citep{degraaffIonisedGasKinematics2024, kokorev_deepest_2026}, so the line 
widths we quote are intrinsic. We fit the parameters by bounded non-linear least squares weighted by the error spectrum.

We tie parameters only within each line family, to limit degeneracies between blended lines. Narrow H$\alpha$ has its own redshift and width. The [N\,\textsc{ii}]\,$\lambda\lambda6548,6584$ doublet shares one redshift and one width, with its ratio fixed at 3. [S\,\textsc{ii}]\,$\lambda\lambda6716,6731$ gets its own redshift and width with free amplitudes. A broad H$\alpha$ component, when included, has its own redshift and width, and [S\,\textsc{iii}]\,$\lambda9069$ and $\lambda9532$ are fitted separately. We bound the FWHM to 100--800\,km\,s$^{-1}$ for narrow lines, 800--5000\,km\,s$^{-1}$ for broad lines, and 100--2500\,km\,s$^{-1}$ for absorption (100--800\,km\,s$^{-1}$ for Na\,\textsc{i}\,D), and confine each redshift to a window around the systemic value ($\pm0.02$ by default). We choose between models, for example with and without a broad H$\alpha$ component, with the Bayesian information criterion (BIC). We define $\Delta{\rm BIC}={\rm BIC}_{\rm simple}-{\rm BIC}_{\rm complex}$ and adopt the more complex model only when $\Delta{\rm BIC}>6$, which \citet{kassBayesFactors1995} call strong evidence and which corresponds to a Bayes factor of $\gtrsim20$. Otherwise we keep the simpler model, which negative values favor. The signal-to-noise ratio (S/N) of a line is its integrated flux divided by the $1\sigma$ flux uncertainty, which includes the covariance between the fitted amplitude and width. Lines with S/N$\,\geq5$ are detections, lines with $3\leq$\,S/N\,$<5$ are tentative, and lines with S/N\,$<3$ are not detected. For undetected [N\,\textsc{ii}] we quote a $3\sigma$ upper limit. The noise rises steeply toward the blue limit of the G395M coverage, where we exclude pixels blueward of 2.76\,$\mu$m (Section~\ref{subsec:spec_redux}). We treat lines that fall just redward of this cut as tentative regardless of their S/N. This applies only to Na\,\textsc{i}\,D in GLIMPSE-12654.

We need a systemic redshift for each galaxy to measure velocity offsets between the members and between line components within each member. In a turbulent multi-galaxy merger, no single galaxy defines the redshift of the whole system, so we measure it galaxy by galaxy from the line that best traces the stars or the star-forming gas. Table~\ref{tab:linefits} lists the fits and Figure~\ref{fig:redshift_lines} shows them.

Black hole masses from broad H$\alpha$ follow \citet{greene_growth_2005},
\begin{align}
\log(M_{\rm BH}/M_\odot)=\;&6.30+0.55\log(L_{\rm H\alpha}/10^{42}\,{\rm erg\,s^{-1}})\nonumber\\
&+2.06\log({\rm FWHM}/10^{3}\,{\rm km\,s^{-1}}),
\end{align}
with Monte Carlo draws over the flux and FWHM. Line luminosities are divided by the magnification $\mu$ at each source position. Bolometric luminosities use $L_{\rm bol}=130\,L_{\rm H\alpha,broad}$ \citep{greene_growth_2005}. H$\alpha$ star formation rates (SFRs) use the \citet{kennicuttStarFormationGalaxies1998} calibration scaled by 0.63 from a Salpeter to a Chabrier IMF \citep{chabrierGalacticStellarSubstellar2003}, ${\rm SFR}=5.0\times10^{-42}\,L_{\rm H\alpha,\,  narrow}$ (SFR in $M_\odot$\,yr$^{-1}$ and $L_{\rm H\alpha}$ in erg\,s$^{-1}$). We quote the H$\alpha$ SFR before dust correction and, where the SED fit constrains the attenuation, also after correcting H$\alpha$ with the dust model of that fit (Section~\ref{subsec:prospector}).

\input{tables/table1_v2}

\subsection{Stellar Populations}\label{subsec:prospector}

We fit the spectral energy distributions with \pros (v1.4, \citealt{johnsonStellarPopulationInference2021}) and FSPS \citep{conroyPropagationUncertaintiesStellar2009, conroy_propagation_2010}, with MIST isochrones \citep{choiMESAISOCHRONESStelLAR2016}, the C3K spectral library, and a Chabrier IMF \citep{chabrierGalacticStellarSubstellar2003}. We adopt the non-parametric continuity star formation history with nine lookback-time bins \citep{leja2019}. The first 3 bins are spaced out as 10, 30, and 100 Myr, with the next 5 bins logarithmically placed up to 90\% of the age of the universe with the last bin set at the age of the universe based on the epoch of observation.  We adopt the \citet{kriekDustAttenuationLaw2013} attenuation curve with extra attenuation of young stars \citep{charlotSimpleModelAbsorption2000}, nebular emission from the FSPS--CLOUDY grid \citep{byler_nebular_2017}, and \citet{draine_infrared_2007} dust emission. We fit the 11-band photometry with a 5\% error floor and multiply the model by the magnification ($\mu=1.5$), so all stellar masses and SFRs are intrinsic. For GLIMPSE-12645, 12654, and 12657 we fit the G395M spectrum at the same time, with the redshift held within $\pm2\times10^{-4}$ of the spectroscopic value, the same LSF as the line fits, noise-inflation and outlier terms, and non-systemic emission or absorption lines masked (e.g., broad, redshifted, or blueshifted lines). The model fit of GLIMPSE-12657 overpredicts F814W (rest frame $\approx1700$\,\AA) by 32\% and underpredicts F115W and F150W ($\approx2400-3200$\,\AA) by 13--21\%, which we attribute to its clumpy star formation, with three distinct peaks in the RGB image (Figure~\ref{fig:rgb}), since a single SFH and dust screen cannot describe both the clumps and the rest of the galaxy. GLIMPSE-12656 and GLIMPSE-12658 are fit to the photometry alone at $z=3.74$. We sample the posteriors with \dynesty \citep{speagleDYNESTYDynamicNested2020}. Table~\ref{tab:sed} lists the results, and Figure~\ref{fig:prospfit} shows the fits.

Stellar masses span nearly two orders of magnitude, from $\log M_\star/M_\odot=9.16$ (GLIMPSE-12645) to $11.03\pm0.25$ (GLIMPSE-12658), and the total sum to $\log M_\star/M_\odot=11.18^{+0.19}_{-0.15}$ . GLIMPSE-12657 and GLIMPSE-12658 form stars actively, and GLIMPSE-12657 lies on the star-forming main sequence \citep{popessoMainSequenceStarforming2023}, although its SFRs carry the near-UV uncertainty noted above. GLIMPSE-12654 and GLIMPSE-12656 have just quenched or are quenching (Section~\ref{subsec:members}). GLIMPSE-12654 is the dustiest member ($A_V=1.9$), followed by GLIMPSE-12657 and 12658 ($A_V\approx1.1-1.2$), while GLIMPSE-12645 and GLIMPSE-12656 have little dust.

\input{tables/table2_v2}

\subsection{The Individual Members}\label{subsec:members}
\nickname consists of a massive, star-forming central galaxy, GLIMPSE-12658, and four galaxies within 17\,kpc of it (projected, image plane, Table~\ref{tab:others}). GLIMPSE-12657 and GLIMPSE-12656 lie closest, 8.2\,kpc to the north and 8.5\,kpc to the south, and GLIMPSE-12654 and GLIMPSE-12645 lie farther out, 15.1\,kpc to the northeast and 16.7\,kpc to the west (Figure~\ref{fig:rgb}). The members differ widely, from a star-forming galaxy with a possible tidal tail (GLIMPSE-12645), to a quenched galaxy with AGN-like line ratios (GLIMPSE-12654), a broad-line AGN (GLIMPSE-12657), and a quenched low-mass galaxy (GLIMPSE-12656). Below we combine the line fits (Section~\ref{subsec:linefits}) and SED fits (Section~\ref{subsec:prospector}) of each member, from the outermost member inward, ending with the central galaxy.

\subsubsection{GLIMPSE-12645}
GLIMPSE-12645 is the outermost member, 16.7\,kpc west of GLIMPSE-12658, and shows a possible tidal tail (Figure~\ref{fig:spec_2d}). Its H$\alpha$ is detected (S/N$\,=23.6$) and fit with a narrow component, and [N\,\textsc{ii}] is not detected ($\log(\mathrm{[N\,II]/H\alpha})<-0.90$, $3\sigma$). The bright, narrow H$\alpha$ line (FWHM$\,=248\pm25$\,km\,s$^{-1}$, rest-frame ${\rm EW}=62.4\pm2.9$\,\AA) gives the systemic redshift, $z=3.735\pm0.001$. [S\,\textsc{iii}]\,$\lambda9532$ is tentative (S/N$\,=3.3$) at $z=3.736\pm0.001$, $+16\pm30$\,km\,s$^{-1}$ from H$\alpha$. The SFR measured from H$\alpha$ is $0.71\pm0.03\,M_\odot$\,yr$^{-1}$ before dust correction. The SED fit gives $A_V=0.43^{+0.22}_{-0.35}$ for the diffuse dust, and the young stars that power H$\alpha$ see additional birth-cloud attenuation \citep{charlotSimpleModelAbsorption2000}. Applying the fitted attenuation to H$\alpha$ ($A_{\rm H\alpha}=0.76^{+0.55}_{-0.65}$) raises the SFR by a factor of $2.0^{+1.3}_{-0.9}$, to $1.4^{+0.9}_{-0.6}\,M_\odot$\,yr$^{-1}$. The H$\alpha$ SFR agrees with the SED-based SFR$_{10}=0.70$ (0.44--1.04)\,$M_\odot$\,yr$^{-1}$ before dust correction, and lies within the uncertainties after it (Figure~\ref{fig:prospfit}).

\subsubsection{GLIMPSE-12654}
GLIMPSE-12654 lies 15.1\,kpc northeast of GLIMPSE-12658 and is the most compact member. We take its systemic redshift from Pa$\delta$ absorption (S/N$\,=4.2$, ${\rm EW}=-8.3\pm2.0$\,\AA), $z=3.741\pm0.002$. In a recently quenched galaxy, Pa$\delta$ absorption arises in the photospheres of the A-type stars that dominate its light, so it traces the stars themselves, whereas its emission lines can be shifted by gas flows or AGN-driven motions. The H$\alpha$ complex is blended with [N\,\textsc{ii}] and [S\,\textsc{ii}], and we fit it with narrow components. Adding a broad H$\alpha$ component and H$\alpha$ absorption is not justified ($\Delta{\rm BIC}=-22.1$). [N\,\textsc{ii}]\,$\lambda6584$ is strong (S/N$\,=15.7$, FWHM$\,=789\pm64$\,km\,s$^{-1}$, ${\rm EW}=25.1\pm1.6$\,\AA), whereas narrow H$\alpha$ is only tentative (S/N$\,=3.9$, ${\rm EW}=5.6\pm1.4$\,\AA), so $\log(\mathrm{[N\,II]/H\alpha})=0.65\pm0.12$. The H$\alpha$+[N\,\textsc{ii}] complex lies at $z=3.741\pm0.001$, $-19\pm109$\,km\,s$^{-1}$ from Pa$\delta$ and consistent with the systemic redshift.

We also detect redshifted Na\,\textsc{i}\,D\,$\lambda\lambda5890,5896$ absorption (S/N$\,=5.3$), which we treat as tentative because it lies at 2.80\,$\mu$m, at the blue limit of the coverage and its and its fitted width sits at the 800\,km\,s$^{-1}$ upper bound. Both the optical-depth fit as well as the partial covering fraction fit puts the absorption redward of systemic, at $z=3.746\pm0.002$ ($\tau_0=0.55\pm0.25$). The offset from the H$\alpha$+[N\,\textsc{ii}] redshift is $\Delta V=+314\pm102$\,km\,s$^{-1}$ ($+295\pm145$\,km\,s$^{-1}$ from Pa$\delta$). We therefore treat the redshifted Na\,\textsc{i}\,D absorption as a tentative detection indicative of neutral gas inflows onto GLIMPSE-12654. 

The SED fit shows that GLIMPSE-12654 has just quenched. Its sSFR over the last 10\,Myr, $\log({\rm sSFR_{10}/yr^{-1}})=-10.19^{+0.33}_{-0.34}$, sits 0.26\,dex below the quiescence threshold of $0.2/t_{\rm H}$ \citep[$-9.93$ at $z=3.74$,][]{carnallSurprisingAbundanceMassive2023}. Its SFR has dropped by a factor of $\approx7$ over the last 100\,Myr, from SFR$_{100}=9.9$ to SFR$_{10}=1.5\,M_\odot$\,yr$^{-1}$.

\subsubsection{GLIMPSE-12657}
GLIMPSE-12657 is the member nearest GLIMPSE-12658, 8.2\,kpc to the north, and shows three star-forming clumps in the NIRCam imaging (Figure~\ref{fig:rgb}). It shows more lines than any other member, including H$\alpha$ with a broad component, [N\,\textsc{ii}], [S\,\textsc{ii}], [S\,\textsc{iii}], and He\,\textsc{i}. [S\,\textsc{iii}] is a reliable tracer of the systemic redshift \citep{kokorev_deepest_2026}, and the stronger $\lambda9532$ line (S/N$\,=15.0$) gives $z=3.744\pm0.001$. The weaker $\lambda9069$ line (S/N$\,=5.5$), fitted separately, agrees ($z=3.744\pm0.001$). The H$\alpha$ complex has strong narrow and broad components. Narrow H$\alpha$ (FWHM$\,=499\pm43$\,km\,s$^{-1}$) has $W_{\rm H\alpha}=102.6\pm13.8$\,\AA, with $\log(\mathrm{[N\,II]/H\alpha})=-0.45\pm0.11$. The broad component (FWHM$\,=2152\pm126$\,km\,s$^{-1}$, S/N$\,=8.2$) is strongly preferred over a narrow-only fit ($\Delta{\rm BIC}=442$). It gives $\log M_{\rm BH}/M_\odot=7.26\pm0.06$ (statistical only, see Section~\ref{sec:caveats}). Narrow H$\alpha$ ($z=3.742\pm0.001$) is blueshifted by $\Delta V=-141\pm21$\,km\,s$^{-1}$ relative to [S\,\textsc{iii}], while broad H$\alpha$ ($z=3.744\pm0.001$) is consistent with it ($-15\pm39$\,km\,s$^{-1}$).

\begin{figure*}
    \centering
    \includegraphics[width=\linewidth]{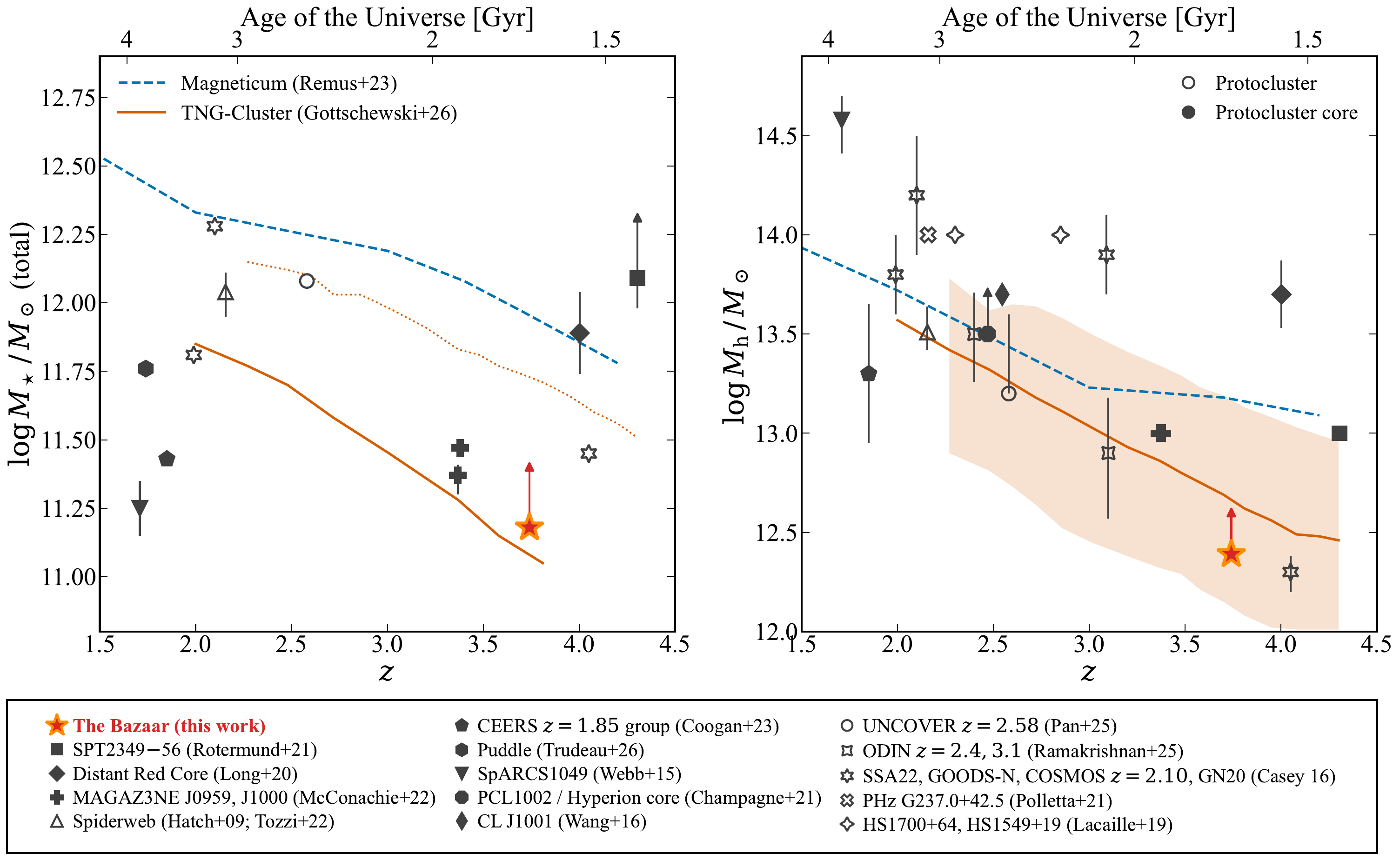}
    \caption{Total stellar mass (left) and halo mass (right) against redshift for \nickname (red star), other proto-BCGs, and every protocluster at $1.5<z<4.5$ with a published halo mass, including the DSFG-rich protoclusters of \citet{casey2016}, named in the panel below. Protocluster cores and proto-BCG systems are filled grey symbols, and the other protoclusters are open grey symbols. For \nickname we plot the summed stellar mass of the five members and the lower bound on its halo mass ($\log M_{\rm h}/M_\odot=12.39$, Section~\ref{sec:protobcg}). The dashed blue line is PCl1, the SPT2349$-$56-like protocluster in Magneticum \citep{remus_young_2023}. The solid orange line is the median progenitor-BCG track in TNG-Cluster \citep{gottschewski_star-forming_2026}. On the left, the dotted orange line is its 90th percentile (the 10th percentile falls below the plotted range). On the right, the orange shading is its 10th--90th percentile range. \nickname has the stellar mass of the median TNG-Cluster progenitor BCG at $z=3.7$ and a halo mass inside their spread, so it represents a more ``typical'' proto-BCG. The other observed cores at $z>3$ are more massive, as expected for cores found through their brightest members, and only GN20 \citep{casey2016} has a similar halo mass.}
    \label{fig:protobcg}
\end{figure*}

He\,\textsc{i}\,$\lambda10830$ has a narrow core and a much broader, blueshifted wing. We fit narrow and broad He\,\textsc{i}, a He\,\textsc{i} absorption component, and narrow and broad Pa$\gamma$, each with its own redshift and width. Narrow He\,\textsc{i} (S/N$\,=5.0$) sits at the [S\,\textsc{iii}] redshift ($-8\pm62$\,km\,s$^{-1}$), and the broad component (FWHM$\,=3990\pm348$\,km\,s$^{-1}$, S/N$\,=10.3$) is blueshifted by $-946\pm178$\,km\,s$^{-1}$ relative to it. The fit prefers including the He\,\textsc{i} absorption ($\Delta{\rm BIC}=9.3$), but the absorption itself, at $-646\pm80$\,km\,s$^{-1}$ from systemic, is not a robust detection (S/N$\,=1.7$). 

\subsubsection{GLIMPSE-12658 and GLIMPSE-12656}
GLIMPSE-12658 is the brightest member and sits at the center of the system, with GLIMPSE-12656 8.5\,kpc to its south. Neither has a secure spectroscopic redshift. GLIMPSE-12656 is undetected, while the GLIMPSE-12658 shutter is centered $0.66''$ (4.8\,kpc) from the galaxy and samples its outskirts. The spectra from the offset shutter show an H$\alpha$ complex with [N\,\textsc{ii}] and [S\,\textsc{ii}]. A single narrow H$\alpha$ component is preferred, since adding a broad component is not justified ($\Delta{\rm BIC}=-15.3$). It is a tentative detection (S/N$\,=3.8$) at $z=3.740\pm0.001$ (FWHM$\,=178\pm170$\,km\,s$^{-1}$, ${\rm EW}=31\pm8$\,\AA). [N\,\textsc{ii}]\,$\lambda6584$ is detected (S/N$\,=7.1$) and stronger than H$\alpha$, with $\log(\mathrm{[N\,II]/H\alpha})=0.45\pm0.13$, and [S\,\textsc{ii}] is tentative (S/N$\,=3.1$). Because this gas sits outside the center of GLIMPSE-12658, we treat its redshift as tentative for the galaxy. GLIMPSE-12656 got one MSA observation, but it shows no continuum and no lines (Figure~\ref{fig:spec_2d}), so we cannot measure its redshift. We still count both as members of the system for three reasons. The gas in the offset shutter lies within 20\,km\,s$^{-1}$ of the system mean. GLIMPSE-12658 sits at the center of the configuration, with GLIMPSE-12656 in its halo. Their photometric redshifts, $z_{\rm EAZY}=3.59\pm0.10$ (GLIMPSE-12658) and $3.68\pm0.15$ (GLIMPSE-12656), are pinned by the Lyman break (F606W) and the Balmer break (F150W$-$F200W) and are consistent with residing in \nickname. Their SED fits therefore use the photometry alone with a redshift fixed at $z=3.74$ (Section~\ref{subsec:prospector}). Fitting H$\alpha$+[N\,\textsc{ii}] at $z=3.74$ in the shutter of GLIMPSE-12656 gives a conservative $3\sigma$ upper limit of $F_{\rm H\alpha}<2.4\times10^{-18}$\, erg\,s$^{-1}$\,cm$^{-2}$, which corrects for the light outside the shutter (a factor of 1.72) and includes a nod-subtraction residual at the H$\alpha$ position (the formal limit is $<0.73\times10^{-18}$). This limit corresponds to SFR(H$\alpha$)$\,<1.1\,M_\odot$\,yr$^{-1}$ (de-lensed, without a dust correction). In its SED fit, GLIMPSE-12656 sits $\approx1.1$\,dex below the main sequence \citep{popessoMainSequenceStarforming2023}, with a declining SFH and a model-predicted Balmer break of $2.01_{-0.40}^{+0.30}$ \citep{roberts-borsani_between_2024}.

\begin{figure}
    \centering
    \includegraphics[width=\columnwidth]{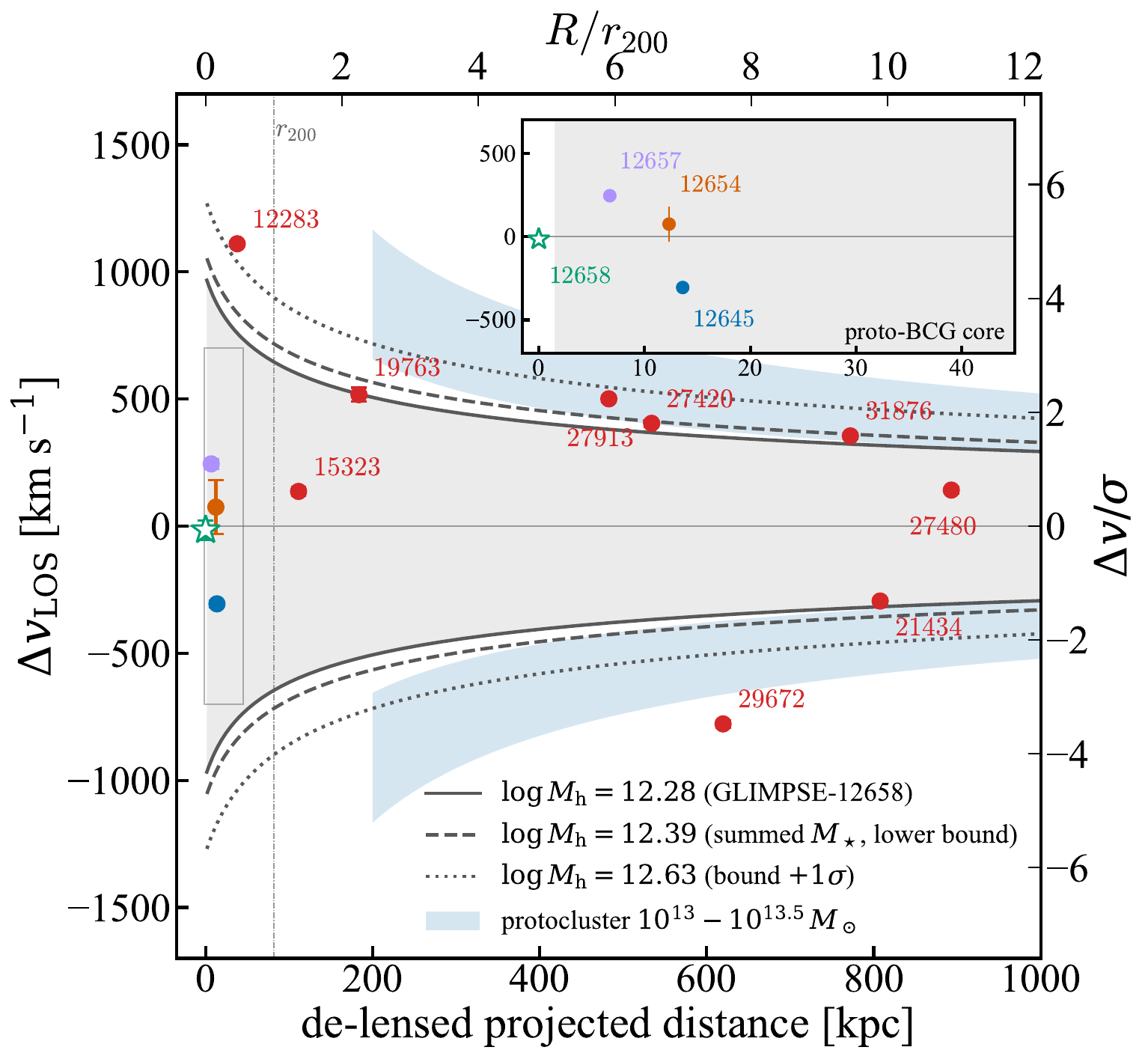}
    \caption{Projected phase space of the 13 galaxies with G395M redshifts at $z\approx3.74$, the line-of-sight velocity relative to $z_{\rm sys}=3.7403$ against the de-lensed projected distance from GLIMPSE-12658 (open star, tentative redshift). The three other members of \nickname with redshifts are in their colors from Figure~\ref{fig:redshift_lines} and the nine other galaxies in red, with $1\sigma$ velocity errors. The curves are the NFW escape velocities at the projected radius for $\log M_{\rm h}/M_\odot=12.28$ (GLIMPSE-12658 alone, solid), 12.39 (the lower bound from the summed stellar mass, dashed), and 12.63 (that bound plus $1\sigma$, dotted), and the dash-dotted line marks $r_{200}$ of the $\log M_{\rm h}/M_\odot=12.28$ halo. The top and right axes give $R/r_{200}$ and $\Delta v/\sigma$ for that halo. The inset zooms on the core within 45\,kpc (grey box). The blue band shows the escape velocity of a point mass of $10^{13}-10^{13.5}\,M_\odot$ beyond 200\,kpc, as expected for the protocluster around the core (Section~\ref{sec:phasespace}).}
    \label{fig:phasespace}
\end{figure}

\subsection{Radial Color Profiles}\label{subsec:annuli}
We also measure annular photometry to measure changes in color radially in each galaxy, following \citet{settonUNCOVERNIRSpecPRISM2024}. GLIMPSE-12654 closely resembles UNCOVER-18407 from that work, which makes a test for a dust gradient worthwhile. Differencing consecutive catalog apertures, centered on the catalog centroid, gives six annuli with edges at $r=0$, $0.05''$, $0.10''$, $0.15''$, $0.20''$, $0.35''$, and $0.70''$ (0--5.1\,kpc in the image plane). We flag annuli that reach a neighbor or have low S/N, and fit each remaining annulus with \eazy \citep{brammerEAZYFastPublic2008} at the spectroscopic redshift to derive rest-frame $U-V$ and $V-J$ colors \citep{whitakerNEWFIRMMediumbandSurvey2011}. These colors are often used to separate populations of quiescent galaxies from star-forming, or dusty galaxies. Radial gradients also help tell quenching pathways apart, for example rapid merger-driven quenching from uniform quenching \citep{edwardMAGAZ3NESpatiallyResolved2026}.

\subsection{Dark-Matter Halo and Stellar Mass}\label{sec:protobcg}

We derive the halo mass of \nickname from the stellar masses of its members, which the deep NIRCam photometry and NIRSpec spectroscopy constrain well. This approach suits a compact core at $z=3.74$, where a dynamical mass would rest on only four redshifts and X-ray and lensing masses remain out of reach. We convert stellar mass into halo mass with the stellar-to-halo mass relation (SHMR) for central galaxies at $z\approx3.7$ from UniverseMachine DR1 \citep{behrooziUNIVERSEMACHINECorrelationGalaxy2019}. UniverseMachine is an empirical model that ties the star formation of galaxies to the growth of their dark-matter halos and is calibrated on observed stellar mass functions, SFRs, quiescent fractions, and clustering, so its SHMR gives the median halo mass of a central galaxy of a given stellar mass and redshift. We need this halo mass to compare \nickname with simulated progenitor BCGs and other protocluster cores (Figure~\ref{fig:protobcg}) and to set the escape velocity in projected phase space (Section~\ref{sec:phasespace}).

Treating GLIMPSE-12658 as the central galaxy, its stellar mass ($\log M_\star/M_\odot=11.03\pm0.25$) gives $\log M_{\rm h}/M_\odot=12.28^{+0.27}_{-0.24}$. The other four members have not yet merged with it but already lie in its halo, so we also convert the summed stellar mass of the five members ($\log M_\star/M_\odot=11.18^{+0.19}_{-0.15}$, Section~\ref{subsec:prospector}), which gives $\log M_{\rm h}/M_\odot=12.39^{+0.24}_{-0.22}$ (Figure~\ref{fig:protobcg}). We treat this value as a lower bound for two reasons. First, the SHMR depends only on stellar mass and not on environment, whereas halos that later become clusters are more massive than average at fixed stellar mass, as the TNG-Cluster progenitors show below. Second, we sum only the five members within 30\,kpc and leave out the other spectroscopic members and photometric candidates (Section~\ref{subsec:sample}), and the footprint does not cover the full core.

In TNG-Cluster, \nickname is consistent with the median progenitor BCG at $z=3.7$ in stellar mass ($\log M_\star/M_\odot\approx11.10$) and in summed SFR$_{10}$ ($\approx250\,M_\odot$\,yr$^{-1}$). Its halo-mass lower bound sits $\approx0.3$\,dex below the TNG-Cluster median but inside its spread (Figure~\ref{fig:protobcg}). TNG-Cluster progenitors are selected by their $z=0$ cluster mass, so they sit in the most massive halos at fixed stellar mass (a stellar-to-halo mass ratio of $\approx2.6\%$, against $\approx6.2\%$ for \nickname). The Magneticum progenitors, chosen to resemble SPT2349$-$56, are 0.6--0.9\,dex more massive \citep{remus_young_2023}.

\nickname also differs from the protocluster cores \citep[see][for a review]{overzierRealmGalaxyProtoclusters2016a} and proto-BCGs \citep{foo_passages_2025, umehataADF22WEBDetectionMolecular2025a, long_emergence_2020, miley2006, kuiper2011, webb2015a, miller_massive_2018, coogan2023, trudeau_euclid_2026} observed so far. The submillimeter-selected cores are larger, with 14 members across $\approx130$\,kpc in SPT2349$-$56 at $z=4.3$ \citep{miller_massive_2018} and ten across $\approx260\times310$\,kpc in the Distant Red Core at $z=4.0$ \citep{long_emergence_2020}, and their members are gas-rich dusty starbursts \citep{casey2016}. \nickname is more compact and more mixed, with its dusty, star-forming, quenching, and low-mass members in separate galaxies. Among the systems at $z>3$ in Figure~\ref{fig:protobcg}, it has the lowest total stellar mass and one of the lowest halo masses. 

\nickname is relatively low-mass compared to its analogs because we only consider the spectroscopically observed galaxies in the central core. Other studies cover $\sim0.1-1$\,Mpc, while we sum only the five galaxies within 30\,kpc and leave out the other spectroscopic members and photometric candidates at larger distances (Appendix~\ref{app:A}), which would raise the total. The other known cores were also found through their brightest members (Section~\ref{sec:onehalo}), and the mixed apertures and halo-mass methods make these offsets approximate. This was done intentionally to have the most pure sample and analysis, but leaves out a significant amount of stellar and dark-matter halo mass. What it does provide is a tentative analysis of the dynamical assembly of this core. 

\subsection{Projected Phase Space}\label{sec:phasespace}

The five members lie within $\approx4''$ (21--30\,kpc) and within $2.3''$ (17\,kpc) of GLIMPSE-12658, at nearly uniform magnification (Section~\ref{subsec:sample}). To test whether these galaxies and the other confirmed members share one halo, we place all 13 galaxy redshifts in projected phase space (Figure~\ref{fig:phasespace}). In clusters, the position of a galaxy in this plane traces how long ago it fell in, since recent arrivals sit at large radii or high velocities and galaxies that have orbited for several billion years sit near the center at low velocity \citep{mahajanVelocityModulationGalaxy2011, jaffeBUDHIESIIPhasespace2015, rheePhasespaceAnalysisGroup2017, kimGradualDeclineStar2023}. We measure each line-of-sight velocity as $\Delta v_{\rm LOS}=c\,(z-z_{\rm sys})/(1+z_{\rm sys})$ relative to the mean redshift of the central four spectrocopic members, $z_{\rm sys}=3.7403$, and the projected distance from GLIMPSE-12658, de-lensed by $\sqrt{\mu}$ with the respective magnification for every galaxy. 

Assuming GLIMPSE-12658 follows an NFW profile \citep{navarroUniversalDensityProfile1997} with the masses from Section~\ref{sec:protobcg} and the concentration--mass relation of \citet{duttonColdDarkMatter2014}, which gives $c_{200}\approx3.4$ at $z=3.74$. For $\log M_{\rm h}/M_\odot=12.28-12.39$, this gives $r_{200}=82-89$\,kpc and $V_{200}=317-345$\,km\,s$^{-1}$. We assume that its velocity dispersion is that of an isothermal sphere, $\sigma=V_{200}/\sqrt{2}\approx224$\,km\,s$^{-1}$, close to the average dispersion ($230$\,km\,s$^{-1}$) of the four core redshifts. Since the true radius of a galaxy is at least its projected radius and the escape velocity falls with radius, a galaxy with $|\Delta v_{\rm LOS}|$ above the escape velocity at its projected radius is unbound whatever its orbit \citep{jaffeBUDHIESIIPhasespace2015}.

All four cluster core members with redshifts lie within $0.2\,r_{200}$ at $|\Delta v_{\rm LOS}|\leq306$\,km\,s$^{-1}$ ($\lesssim1.4\sigma$), well below the escape velocity of $\approx870-1050$\,km\,s$^{-1}$. In clusters at $z\lesssim1$, galaxies this close to the center and this slow fell in several Gyr ago \citep{rheePhasespaceAnalysisGroup2017, kimGradualDeclineStar2023}. The core members fall in the early and intermediate in-fall zones of \citet{kimGradualDeclineStar2023}, whose mean infall times of 4.5--5.1\,Gyr exceed the 1.7\,Gyr age of the Universe at $z=3.74$. The phase-space positions of the four core members therefore show that they are bound to the halo, not that they have orbited in it for long. This does not depend on the tentative redshift of GLIMPSE-12658. If we set it to the redshift of the lowest- or highest-redshift member of the core, every member still stays well below the escape velocity. Farther out, GLIMPSE-15323 and GLIMPSE-19763 lie at $1.3-2.1\,r_{200}$ and at or below the escape velocity of the summed-mass halo, where galaxies on their first infall are found in clusters \citep{rheePhasespaceAnalysisGroup2017, kimGradualDeclineStar2023}. In total, 10 of the 13 galaxies lie below the escape velocity of the summed-mass halo as shown in Fig.~\ref{fig:phasespace}. Because this halo mass is a lower bound, so are these escape velocities, which makes these members more likely to be bound. GLIMPSE-12283, at 38\,kpc and $+1111$\,km\,s$^{-1}$, exceeds it even for a halo $1\sigma$ more massive ($\log M_{\rm h}/M_\odot=12.63$), so it is either passing through on a fast first approach or not bound to this halo. GLIMPSE-27913 and GLIMPSE-29672, at 480 and 620\,kpc (Table~\ref{tab:others}), also lie above it. A protocluster that grows into a cluster of $3-10\times10^{14}\,M_\odot$ holds $\approx40\%$ of its mass within an effective radius of $\approx1$\,Mpc (proper) at $z\approx3.7$ \citep{chiang2013}, which suggests $\sim10^{13}-10^{13.5}\,M_\odot$ within 0.5\,Mpc (blue band in Figure~\ref{fig:phasespace}). GLIMPSE-27913 would be bound for $\gtrsim10^{13.1}\,M_\odot$ within its radius and GLIMPSE-29672 for $\gtrsim10^{13.5}\,M_\odot$, so both are consistent with falling into the larger structure for the first time. At these distances the Hubble flow ($\approx230$\,km\,s$^{-1}$ at 0.6\,Mpc) is comparable to their velocities, so their membership remains tentative.

Phase-space diagnostics were developed for virialized clusters, and a $z\approx3.7$ core is still assembling, so we use them here to test whether the members share one halo rather than to time their infall. The members are consistent with sharing one halo, since all four core members and 10 of the 13 galaxies lie below the escape velocity. The core is, however, not yet relaxed. Its five members are still separate galaxies within 30\,kpc, and with a typical de-lensed radius of $\approx13$\,kpc and $\sigma\approx230$\,km\,s$^{-1}$ its crossing time is only $\approx55$\,Myr. Dynamical friction should bring GLIMPSE-12657 and GLIMPSE-12654, each $\approx5-6$ times less massive in stars than GLIMPSE-12658, onto the central within $\approx0.05-0.5$\,Gyr, and the low-mass GLIMPSE-12645 and GLIMPSE-12656 within $\approx0.3-2.5$\,Gyr \citep{boylan-kolchinDynamicalFrictionGalaxy2008, kitzbichlerCalibrationRelationAbundance2008}. These times use stellar-mass ratios and projected radii, so they are approximate, but they show that the core cannot keep its present form for more than a few hundred Myr. The possible tidal tail of GLIMPSE-12645 points the same way. Together with its stellar mass, SFR, and halo mass, which match a simulated progenitor BCG (Section~\ref{sec:protobcg}), the projected distances and velocities of the members make \nickname a likely protocluster core that is still assembling, and we refer to it as one hereafter, with these galaxies as the progenitors of its BCG. Because its members are still separate, we can also study how they interact with one another and with their shared environment, which we do in Section~\ref{sec:discussion}.

\section{Discussion}\label{sec:discussion}

\subsection{In-situ growth and rapid compaction}\label{sec:isolation}

\begin{figure*}
    \centering
    \includegraphics[width=\linewidth]{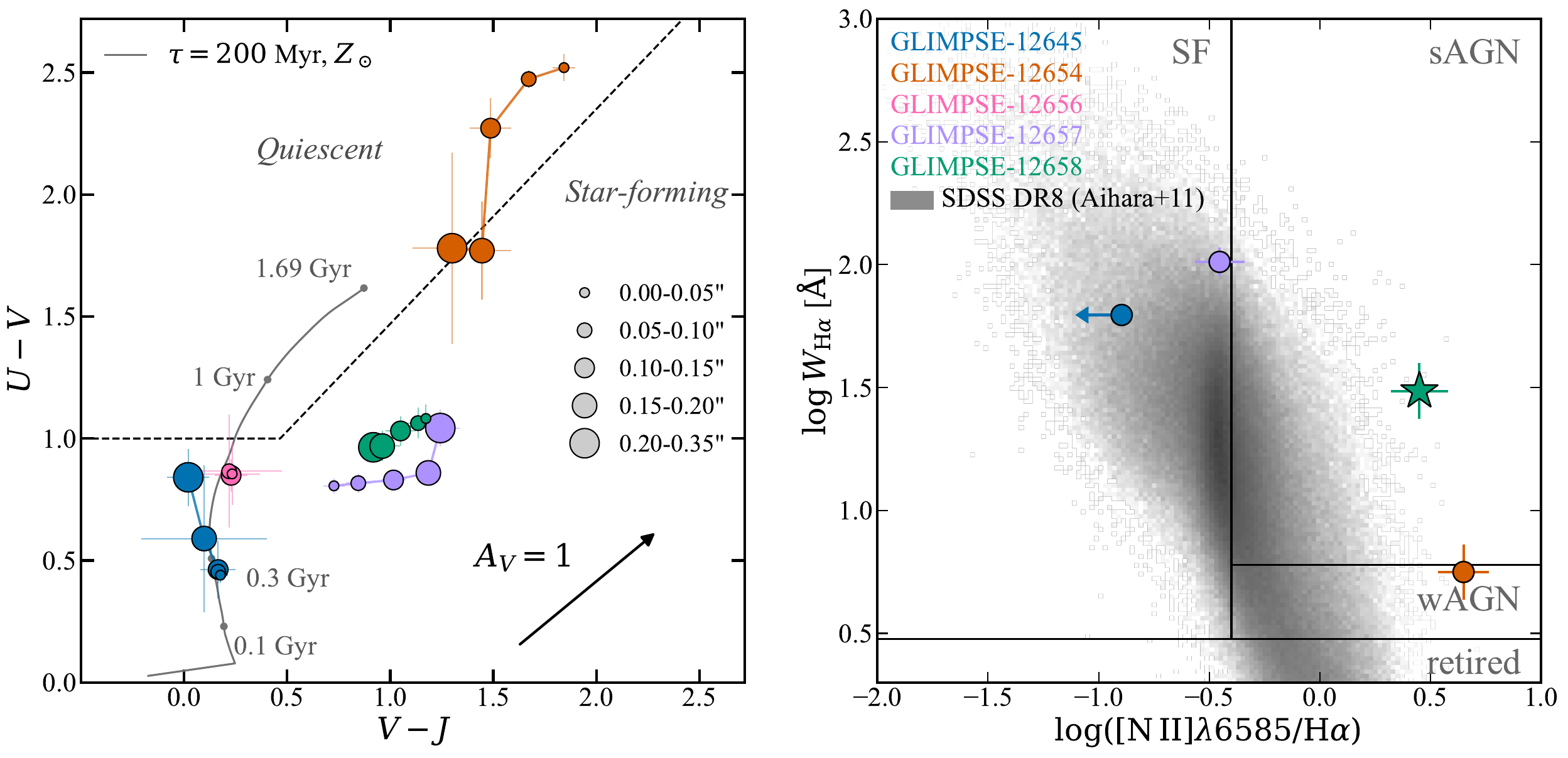}
    \caption{The left panel shows the rest-frame $U-V$ versus $V-J$ of the annuli of the five members, from \eazy fits to the catalog-aperture photometry. Colors follow the members as in Figure~\ref{fig:rgb} (key in the upper right of the right panel), and the marker size grows with the annulus radius as smaller point sizes correspond to smaller radii. The grey curve is an FSPS track for an exponentially declining SFH ($\tau=200$\,Myr, solar metallicity, no dust) at $z=3.74$. The right panel shows the WHAN diagram (H$\alpha$ equivalent width versus [N\,\textsc{ii}]\,$\lambda6584$/H$\alpha$) using narrow H$\alpha$ in all cases \citep{cid_fernandes_comprehensive_2011}. The grey density shows SDSS DR8 galaxies at $z=0.02-0.4$ \citep{EighthDataRelease}. Together, the two panels show environmental and internal processes at work side by side. GLIMPSE-12645 is tentatively redder in $U-V$ in its outermost annulus, as expected if tides from the central remove its outer gas and stars first, while GLIMPSE-12654 is reddest at its dusty center. In the WHAN diagram, GLIMPSE-12654 and the gas near GLIMPSE-12658 fall among the AGN, pointing to AGN or shock ionization, and GLIMPSE-12657, which hosts a broad-line AGN, sits on the boundary with strong AGN.} 
    \label{fig:annular}
    \label{fig:whan}
\end{figure*}

GLIMPSE-12657 shows the most emission lines in the system, and its SFR has stayed high over the last 100\,Myr (SFR$_{100}=38$ to SFR$_{10}=54\,M_\odot$\,yr$^{-1}$, Figure~\ref{fig:prospfit}), although its poorly fit near-UV makes both values uncertain (Section~\ref{subsec:prospector}). At 8\,kpc and $245$\,km\,s$^{-1}$ from GLIMPSE-12658, and with a merger time of $\lesssim0.3$\,Gyr (Section~\ref{sec:phasespace}), it is likely in the early stages of a $\sim$1:6 gas-rich merger, in which tidal torques drive gas to the nucleus and feed both star formation and black hole accretion \citep{mihosGasdynamicsStarburstsMajor1996, springelBlackHolesGalaxy2005, hopkinsCosmologicalFrameworkCoEvolution2008, kimmigBlowingOutCandle2025a}. Its clumpy, irregular light, which overlaps the envelope of GLIMPSE-12658 (Figure~\ref{fig:rgb}), may reflect this interaction, although gas-rich disks at this redshift are often clumpy without a merger \citep{elmegreenResolvedGalaxiesHubble2007, guoClumpyGalaxiesCANDELS2015}. In the WHAN diagram which compares the equivalent of H$\alpha$ to the [N\,\textsc{ii}]/H$\alpha$ ratio (\citealt{cid_fernandes_comprehensive_2011}, right panel of Figure~\ref{fig:whan}), GLIMPSE-12657 sits just on the star-forming side despite its broad H$\alpha$ with a FWHM of $2152\pm126$\,km\,s$^{-1}$ making it a likely composite system. Its black hole mass, $\log M_{\rm BH}/M_\odot=7.26\pm0.06$, lies between the local relations for bulges ($\approx7.8$, \citealt{kormendy_coevolution_2013}) and for AGN hosts ($\approx6.7$, \citealt{reinesRelationsCentralBlack2015}). Unlike many \jwst broad-line AGN at $z\sim4-7$ \citep{harikane_jwstnirspec_2023, pacucci_jwst_2023, maiolino_jades_2024}, it is not overmassive, and it grows along with its stars, as in high-redshift quiescent galaxies \citep{newmanStellarDynamicalMass2026, carnallMassiveQuiescentGalaxy2023}. This suggests that overmassive black holes are not universal at $z>3$, and that some black holes appear to grow in step with their host galaxies following the local scaling relations.

Gas-rich mergers, mostly minor ones, also drive the compaction that builds dense stellar cores \citep{zolotovCompactionQuenchingHighz2015}. The strong He\,\textsc{i}\,$\lambda10830$ emission of GLIMPSE-12657, the He\,\textsc{i} line most sensitive to density and radiative transfer effects \citep{bergAURORASurveyRobust2026}, points to dense ionized gas, as around the Little Red Dot GLIMPSE-17775 behind the same cluster \citep{kokorev_deepest_2026}. If this gas sits in the center, it could be building a compact core.

GLIMPSE-12654 shows where such a core leads. It is the dustiest and most compact member, with $n\approx4$ and a de-lensed $R_{\rm e}\approx0.29$\,kpc from a \pysersic fit to F356W (\citealt{pashaPysersicPythonPackage2023}, following \citealt{zhang_everything_2026}), below the PSF FWHM and so uncertain by at least 25\%. It quenched fast, forming 40\% of its stellar mass in the $\approx0.36$\,Gyr between $t_{50}$ and $t_{90}$, while its SFR fell by a factor of $\sim7$ over the last 100\,Myr (Section~\ref{subsec:members}), and its annuli trace a quenched, dusty center inside younger outskirts (Figure~\ref{fig:annular}). Inside $0.15''$, $U-V$ falls from 2.52 to 2.27 and $V-J$ from 1.84 to 1.49, roughly along the dust vector, so with $A_V=1.9$ its center is reddened by dust \citep{settonUNCOVERNIRSpecPRISM2024, siegelUNCOVERSignificantReddening2025}. At $0.15-0.20''$, $U-V$ drops by a further $0.50\pm0.23$ ($2.2\sigma$) while $V-J$ stays nearly flat (1.49 to 1.45), as expected from a younger or still star-forming population and not from less dust. This is the signature of inside-out quenching \citep{edwardMAGAZ3NESpatiallyResolved2026}. GLIMPSE-12654 is barely resolved, so its inner annuli lie within the PSF and are not independent, and only the step beyond $0.15''$ probes structure outside its core. A compaction event, perhaps set off when a fly-by of GLIMPSE-12658 destabilized its disk, likely fed a central starburst that built up dust and used up the gas quickly \citep{kimmigBlowingOutCandle2025a}. GLIMPSE-12654 matches other high-redshift post-starburst galaxies in size \citep{kawinwanichakijConnectingEnvironmentStar2026, settonUNCOVERNIRSpecPRISM2024, weibelRUBIESRevealsMassive2025, degraaffEfficientFormationMassive2025, deugenioDustyQuenchingcandidateAGN2026} but not in environment. Either the environment plays no role in forming such galaxies, or their analogs live in denser environments than are currently known.

Its strong [N\,\textsc{ii}] and weak H$\alpha$ place GLIMPSE-12654 among the weak AGN, and the missing broad H$\alpha$ still allows an obscured or fading AGN. The tentative, redshifted Na\,\textsc{i}\,D absorption (Figure~\ref{fig:redshift_lines}, Section~\ref{subsec:linefits}) suggests that gas is still flowing onto it. If so, quenching may be temporary, and like a galactic fountain the gas could refill the reservoir and lead to rejuvenation \citep{royJWSTRevealsPowerful2024, bevacqua_feeding_2026, shapiro_consequences_1976, bregmanGalacticFountainHighvelocity1980, normanDiskHaloInteractionSuperbubbles1989, tremblayColdClumpyAccretion2016, tremblayGalaxyscaleFountainCold2018, voitGlobalModelCircumgalactic2017}. If quenching persists, either maintenance-mode feedback from its own AGN (internal) or heating in the halo of GLIMPSE-12658 (environmental) keeps the gas from forming stars. The gas may be its own outflow falling back or come from GLIMPSE-12657 or GLIMPSE-12658. Gas flows in and around massive halos differ widely between simulations \citep{crainHydrodynamicalSimulationsGalaxy2023, wrightBaryonCycleModern2024, medlockQuantifyingBaryonicFeedback2025}, so a confirmed inflow would help tell them apart.

\subsection{Environmental quenching and a hot central halo}\label{sec:environment}

GLIMPSE-12658, the most massive and most star-forming member, is the galaxy into which the others will fall, and its vigorous star formation is common in proto-BCGs \citep{seymour2012, webb2015a, miller_massive_2018, coogan2023} and in BCGs at $z\gtrsim1$ \citep{webb2015b, mcdonald2016, bonaventura2017}. The shutter $0.66''$ (4.8\,kpc) from its center shows $\log(\mathrm{[N\,II]/H\alpha})=0.45\pm0.13$ and broad [N\,\textsc{ii}] (FWHM$\,=712\pm130$\,km\,s$^{-1}$). Such a high ratio far from the center most likely comes from AGN-driven shocks \citep{hoSAMIGalaxySurvey2014, zhuCommonExcitationPatterns2026} or virial shocks \citep{dekelGalaxyBimodalityDue2006}, or from AGN photoionization. Hot evolved stars give such ratios only at $W_{\rm H\alpha}<3$\,\AA\ \citep{cid_fernandes_comprehensive_2011}, well below the $31\pm8$\,\AA\ here. This points to AGN shocks or AGN photoionization in the gas around GLIMPSE-12658, and/or virial shocks from a heating halo or tidal interactions between neighbors.

Simulations predict that such a hot halo can already exist. A $z>3$ core is not expected to hold a virialized ICM \citep{sarazinXrayEmissionClusters1986}, but the $z\approx4.2$ protoclusters of Magneticum already hold $\approx1$\,keV gas (Section~\ref{sec:intro}), while cold filaments still reach deep inside \citep{remus_young_2023}. The halo of GLIMPSE-12658 is $\sim4-10$ times less massive, so a halo heated by merger- and AGN-driven shocks is more likely than an early ICM. Halos of $\sim10^{12}-10^{13}\,M_\odot$ at $z\gtrsim2$ can hold such an atmosphere and still feed the central through cold, dense streams \citep{dekelGalaxyBimodalityDue2006, dekelColdStreamsEarly2009}. The same simulations build the ICL early, with ICL fractions that change little before $z\sim2$ \citep{brownConsistentComparisonIntracluster2026}, although stripping becomes an important channel only below $z\approx4$ \citep{jooTracingFormationHistory2025, jooMatureStillGrowing2026} \citep[see][for reviews]{continiOriginEvolutionIntraCluster2021, montesFaintLightGroups2022}. In TNG-Cluster and the Manhattan Suite, $\approx69-74\%$ of the ICL stars of protoclusters are stripped from galaxies inside the main halo \citep{werner_intracluster_2026}, although Magneticum leaves little of the $z\approx4.2$ stellar mass in stripped material \citep{remus_young_2023}.

If such a halo surrounds GLIMPSE-12658, the cold gas streams onto the central galaxy should allow for residual star formation in the midst of a hot halo. The inferred star formation of GLIMPSE-12658 and the observed star formation from the narrow H$\alpha$ line of GLIMPSE-12657 suggest that there is indeed residual star formation even as the infalling satellites are tidally stripped and heated by the surrounding hot halo. Close to the central galaxy, tides should also pull out their stars, which would seed the ICL, like the diffuse light already seen around assembling centrals at $z\sim2$ \citep{werner_intracluster_2023, coogan2023, trudeau_euclid_2026, webb2015a}, which makes up $\approx17\%$ of the light of XLSSC~122 at $z=1.98$ \citep{jooMatureStillGrowing2026}. Over longer times, the heated gas may also keep the central galaxy from re-accreting gas once the cold streams are cut off \citep{dekelGalaxyBimodalityDue2006}. In TNG-Cluster, BCGs first quench once the energy injected by the central black hole exceeds the binding energy of the BCG \citep{gottschewski_star-forming_2026}, and in observed BCGs the fuel shifts from gas-rich mergers at high redshift to ICM cooling later \citep{mcdonald2016}.

The annuli of the other members (Section~\ref{subsec:annuli}, Figure~\ref{fig:annular}) show how their colors change with radius, and GLIMPSE-12654 is discussed in Section~\ref{sec:isolation}. GLIMPSE-12657 gets redder outward in $V-J$ (0.73 to 1.24) but stays flat in $U-V$ (0.81 to 1.04). It hosts a broad-line AGN, so its central annuli may include AGN continuum. GLIMPSE-12658 is mildly bluer outward ($U-V$ from 1.08 to 0.96). GLIMPSE-12656 is flat ($U-V\approx0.85-0.87$) over the four annuli we can use. Beyond $0.20''$ its light blends into the halo of GLIMPSE-12658. GLIMPSE-12645 may go the other way from GLIMPSE-12654. Its inner four annuli are flat within the errors ($U-V=0.44-0.59$), but its outermost annulus at $0.20-0.35''$ is redder ($U-V=0.84\pm0.12$) and bluer in $V-J$ (0.02, against 0.18 at the center). This annulus may include light from a neighbor, so the gradient is tentative, but if real it would point to older or less star-forming outskirts rather than dust.

GLIMPSE-12645 shows these signs. It has a possible tidal tail extending $\sim0.8''$ ($\approx4-5$\,kpc de-lensed, Figure~\ref{fig:spec_2d}), and its star formation declined only recently, although it is still star-forming in the WHAN diagram in Figure~\ref{fig:whan}. Its outermost annulus is tentatively redder in $U-V$ and bluer in $V-J$, which would point to older or less star-forming outskirts rather than dust. Its centrally concentrated star formation and possibly redder outskirts may point to outside-in quenching, which both ram pressure and tides can produce. The tail tells them apart. Ram pressure acts only on the gas, so a ram-pressure tail holds gas and young, clumpy stars that formed in it later, while tides also pull out the existing, older stars \citep{boselliRamPressureStripping2022}. The tail of GLIMPSE-12645 therefore points to tidal stripping by GLIMPSE-12658, and its stars could add to the future ICL, which in simulations is built from stars tidally stripped from the outskirts of infalling galaxies \citep{pearceDisentanglingAssemblyCentral2026}. Such tails fade within a few hundred Myr \citep{pawlikOriginsPoststarburstGalaxies2018}, so the encounter that produced it is recent, consistent with the recent decline of its star formation. Stripping this close to a central galaxy is rare at $z>3$. The only other case, a galaxy stripped by ram pressure in a $z=3.06$ group, lies $\approx60$\,kpc from the group center \citep{li_post-starburst_2026}. Ex-situ growth dominates the growth of massive galaxies at $z\lesssim2-3$ and of BCGs at $z\lesssim1$ in simulations \citep{oserTwoPhasesGalaxy2010, deluciaHierarchicalFormationBrightest2007}, and is observed in BCGs at $z\lesssim1$ \citep{lidman2012, lidman2013, webb2015b}, so GLIMPSE-12645 shows it already at work at $z=3.7$, supporting the co-evolution of centrals and their ICL \citep{ahvazi_progenitors_2024, mayesProgenitorGalaxiesIntracluster2026}.

GLIMPSE-12656 is quenched with no signs of an AGN which is confirmed by the lack of emission lines and its declining SFH in the last $\sim200$ Myr. At $\log M_\star/M_\odot\approx9.2$, a temporary pause after a burst is also possible, since such ``napping'' galaxies are common at this mass at $z=4-7$ \citep{khullarCaughtNappingJWST2026}. GLIMPSE-12656 shares the strong Balmer break and declining SFH of these napping galaxies, but its UV is slightly redder than their selection, and our H$\alpha$ limit is not deep enough to test it. Its position instead favors environmental quenching. GLIMPSE-12656 lies only 8.5\,kpc (projected, image plane) from GLIMPSE-12658 and is therefore likely quenched by gas heating in the turbulent halo \citep{dekelGalaxyBimodalityDue2006}, harassment \citep{mooreGalaxyHarassmentEvolution1996}, or both, and these close encounters may themselves trigger such pauses \citep{khullarCaughtNappingJWST2026}. That would make it an early exception in the Magneticum simulations, where the quiescent fraction at $z\approx4.2$ is only $\approx10\%$ and does not track halo mass, richness, or total SFR \citep{remus_young_2023}. It is therefore possible that GLIMPSE-12658 is directly responsible for quenching GLIMPSE-12645 and GLIMPSE-12656 through its hot halo, acting on its satellites as a cluster core would at lower redshift. The kinematics of the core also constrain how fast this quenching acts. In clusters at $0.3<z<1.1$, the stellar ages of members rise by only $\approx0.7$\,Gyr in the several Gyr after infall, which points to slow starvation \citep{kimGradualDeclineStar2023}. A core that should merge within a few hundred Myr leaves no time for such slow quenching, so any environmental quenching of GLIMPSE-12645 and GLIMPSE-12656 must be fast, through tidal stripping, ram pressure, or harassment. GLIMPSE-12645 has the largest velocity offset of the core members ($-306$\,km\,s$^{-1}$) and a possible tidal tail, as expected after a recent infall on a radial orbit. All nine galaxies with redshifts outside the core show strong emission lines (Appendix~\ref{app:A}), so the only quenched or quenching galaxies with redshifts lie within 30\,kpc of GLIMPSE-12658. Their redshifts come from emission lines, so this contrast may partly reflect selection, but it is what environmental quenching in the core would produce.

\begin{figure*}
    \centering
    \includegraphics[width=\linewidth]{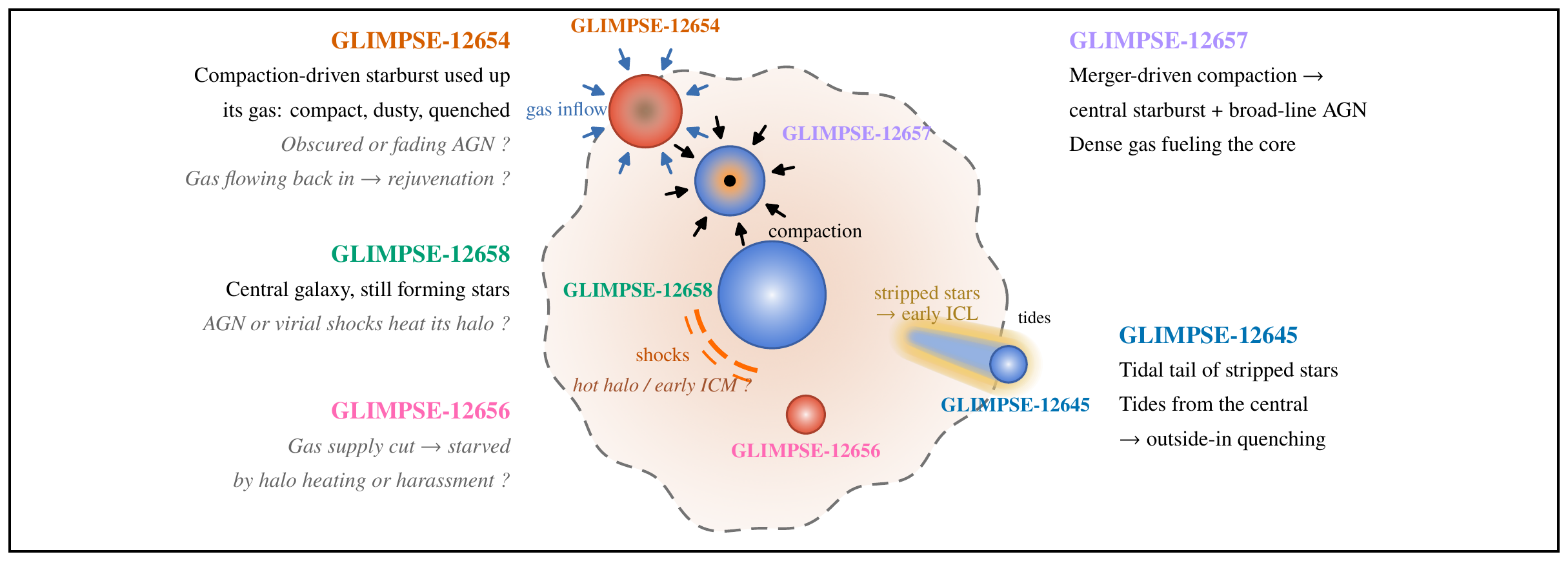}
    \caption{A visual diagram highlighting the complex interplay between internal and environmental processes. The internal processes of AGN feedback are potentially influencing the surrounding environment driving the quenching of lower-mass neighbors as they contribute to the forming ICL.}
    \label{fig:schematic}
\end{figure*}

\subsection{How internal and environmental processes act together}\label{sec:onehalo}

Sections~\ref{sec:isolation} and \ref{sec:environment} treated the internal and environmental processes in \nickname separately, but within 30\,kpc they act side by side. A merger-fed starburst with a growing black hole (GLIMPSE-12657) sits next to a compact, dusty galaxy that quenched from the inside out (GLIMPSE-12654). Around them, shocked gas surrounds GLIMPSE-12658, one satellite is being tidally stripped (GLIMPSE-12645), and another is quenched (GLIMPSE-12656). Each of these phases is short. AGN duty cycles, post-starburst phases, and tidal features last $\sim10^{8}$\,yr \citep{alexanderWhatDrivesGrowth2025, bezansonNowYouSee2022, settonSQuIGGvecLESurveyMassive2020, pawlikOriginsPoststarburstGalaxies2018}, and merger-driven starbursts last $\sim10^{7.5}-10^{8}$\,yr \citep{mihosGasdynamicsStarburstsMajor1996}. So many short phases are unlikely to line up by chance when the Universe was only 1.7\,Gyr old, which is what makes the system bizarre. More plausibly, the compact merger \emph{synchronizes} them (Figure~\ref{fig:schematic}), and because the core should merge within a few hundred Myr (Section~\ref{sec:phasespace}), we catch them while they overlap.

This synchronization connects the internal and environmental processes causally, in both directions. Stellar mass sets which process quenches each member, but the processes drive one another. In the massive members ($\log M_\star/M_\odot\gtrsim10.3$), the environment switches on the internal processes. Tidal torques in the merger likely feed both the star formation and the broad-line AGN of GLIMPSE-12657, and a fly-by of GLIMPSE-12658 likely compacted GLIMPSE-12654, whose central starburst then used up its gas. In the other direction, the internal processes of the central galaxy set the environment that quenches the low-mass satellites. The gas around GLIMPSE-12658, shocked by its AGN or by the assembling halo, can keep GLIMPSE-12656 from forming stars, and the tides of GLIMPSE-12658 strip GLIMPSE-12645, whose stars may seed the future ICL.

This coupling sets \nickname apart from galaxies at lower redshift. \citet{peng2010} found that mass and environmental quenching act independently of each other at $z\lesssim1$, where satellites are quenched by an established group or cluster halo. In \nickname the two are linked. The merger triggers internal quenching in the massive members, and the central galaxy, as it grows, creates the environment that quenches its satellites, so environmental quenching here is itself a product of internal growth. The coupling should persist as the core assembles. GLIMPSE-12658 should keep growing through the gas-rich mergers of its satellites until its halo reaches $\log M_{\rm h}/M_\odot\approx13.8$ at $z\approx1.7$, where progenitor BCGs in TNG-Cluster first quench \citep{gottschewski_star-forming_2026}. If this picture holds, environmental quenching already acts at $z\approx3.7$ in the most compact and turbulent systems, long before a cluster halo forms, and it begins as a consequence of the internal growth of the central galaxy.

\label{sec:caveats}
Testing this causal chain requires resolving each component of the merger, and spatially resolved spectroscopy is the most direct way to do so. Our picture rests on a few assumptions that such data can test. GLIMPSE-12658 and GLIMPSE-12656 are not spectroscopically confirmed, so their SED fits use photometry at a fixed redshift, and the SFR of GLIMPSE-12658 spans 45--1230\,$M_\odot$\,yr$^{-1}$. The halo masses rest on an SHMR and on stellar masses summed over only the five core members, and the hot halo is inferred from a single shutter 4.8\,kpc from GLIMPSE-12658. Other measurements carry the uncertainties given in Section~\ref{sec:analysis}, including the tentative Na\,\textsc{i}\,D absorption and the prior-dependent SFHs \citep{carnall2019, leja2019, degraaffEfficientFormationMassive2025}. 

NIRSpec integral-field spectroscopy would map the whole system in three dimensions. It would give GLIMPSE-12658 and GLIMPSE-12656 redshifts from their own centers, resolve the line ratios and kinematics of each member and of the gas between them, map the extent of the shock-heated gas, and provide the velocities needed to weigh the halo dynamically. ALMA observations of the molecular gas would measure the reservoirs that could fuel future rejuvenation, test whether gas is flowing onto GLIMPSE-12654, and reveal any obscured star formation. A thermal Sunyaev--Zel'dovich or deep X-ray measurement, like that of the Spiderweb \citep{dimascoloFormingIntraclusterGas2023}, would test whether the halo is already thermalized, as \citet{remus_young_2023} predict at $z\approx4$. Together, these observations would follow the causal chain in \nickname, from merger to halo heating to quenching, one component at a time.

\section{Summary}\label{sec:summary}
We presented \nickname, a compact system of five galaxies at $z=3.74$ behind Abell~S1063, using GLIMPSE NIRCam imaging and GLIMPSE-\textit{D} NIRSpec G395M spectroscopy. Our main findings are as follows.
\begin{enumerate}
    \item The five members span $\approx4''$ (21--30\,kpc). Three are spectroscopically confirmed, the central GLIMPSE-12658 has a tentative redshift from a shutter $0.66''$ off its center, and GLIMPSE-12656 is undetected. The four redshifts span 550\,km\,s$^{-1}$ ($z_{\rm sys}=3.7403$). GLIMPSE-12658 ($\log M_\star/M_\odot=11.03\pm0.25$) sits in a halo of $\log M_{\rm h}/M_\odot=12.28^{+0.27}_{-0.24}$, the summed stellar mass gives a lower bound of $\log M_{\rm h}/M_\odot=12.39$, and the system ($\log M_\star/M_\odot=11.18$ in total) lies on the median stellar-mass track of TNG-Cluster progenitor BCGs. The four members with redshifts lie within $0.2\,r_{200}$ and well below the escape velocity of its halo, as do 10 of the 13 galaxies with redshifts, so \nickname is likely the core of a future cluster, with its members as the progenitors of its BCG.
    \item We identify clear internal processes that regulate the massive members, which likely went through merger-driven compaction. GLIMPSE-12657 represents the initial state. Its high SFR and strong, density-sensitive He\,\textsc{i}\,$\lambda10830$ emission point to dense central gas fed by a wet merger, and its broad-line AGN has a black hole mass consistent with the local scaling relations, so its black hole and stars appear to grow together rather than the black hole growing first.
    \item GLIMPSE-12654 represents the final state, with a compact, dusty core, a quenched SFH, and AGN-like line ratios. Its compaction, perhaps set off by a fly-by of GLIMPSE-12658, likely fed a central starburst that used up its gas quickly. However, its tentative, redshifted Na\,\textsc{i}\,D absorption suggests that gas is still flowing in, which could replenish its reservoir and make future rejuvenation possible.
    \item We also identify environmental processes that may regulate the low-mass members. The high [N\,\textsc{ii}]/H$\alpha$ ratio in the offset shutter of GLIMPSE-12658 suggests AGN-driven or virial shocks that heat the central halo. This hot halo may keep GLIMPSE-12656 from forming stars, as it shows no detectable H$\alpha$ emission, while tides from GLIMPSE-12658 are likely stripping GLIMPSE-12645, which shows a possible tidal tail and tentatively redder outskirts.
    \item Each of these phases is short, of order $\sim10^{8}$\,yr, so they are unlikely to coincide by chance within 30\,kpc. The shared halo and the close interactions of its members may instead synchronize in-situ growth, tidal stripping, halo heating, and rapid quenching, which lets us follow these processes, and how they connect, inside one halo.
\end{enumerate}

Systems like \nickname are important but rare in current samples, because nearly every known proto-BCG or protocluster core was found through its active members, around submillimeter-bright starbursts \citep{miller_massive_2018, oteo_extreme_2018}, radio galaxies \citep{miley2006}, quasars, or Ly$\alpha$ and H$\alpha$ emitters \citep{overzierRealmGalaxyProtoclusters2016a, albertsClustersProtoClustersInfrared2022}. These tracers catch a core in its most gas-rich, star-forming, or AGN-dominated phase, and would miss a core of moderately star-forming and quiescent members like \nickname. Yet simulations find that the cores of $\approx10-16\%$ of massive clusters assemble early, at $z>3$ \citep{rennehan_rapid_2020}, and because \nickname sits on the median TNG-Cluster track, such cores may be the typical proto-BCGs at $z>3$ rather than the exception. Finding them requires searches that select on a massive central and its environment together, since the most massive galaxies at high redshift do not always become BCGs. Massive quiescent galaxies \citep{mcconachie2022} and compact overdensities in 2D density maps \citep{mcconachieWhereGalaxiesGo2025} are promising signposts. Wide-area imaging from \textit{Euclid} and the \textit{Nancy Grace Roman Space Telescope} will find large samples of candidate cores, with \textit{Euclid} alone expected to find $\sim400$ assembling BCGs \citep{trudeau_euclid_2026}, and deep \jwst imaging and spectroscopy can confirm them at $z>3$. Understanding how internal and environmental processes interact within each core, however, will require spatially resolved spectroscopy of every member, with the \jwst/NIRSpec IFU now and with integral-field spectrographs on 30\,m-class telescopes in the future. If \nickname is typical, environmental quenching did not wait for clusters to form, and it began in the turbulent cores where BCGs were born.

\begin{acknowledgments}
This work is based on observations made with the NASA/ESA/CSA \textit{James Webb Space Telescope}, obtained at the Space Telescope Science Institute, which is operated by the Association of Universities for Research in Astronomy, Incorporated, under NASA contract NAS5-03127. Support for Program number JWST-GO-6882 was provided through a grant from the STScI under NASA contract NAS5-03127. The \jwst data presented in this article were obtained from the Mikulski Archive for Space Telescopes (MAST) at the Space Telescope Science Institute. The specific observations analyzed can be accessed via \dataset[10.17909/4byn-fe55]{https://doi.org/10.17909/4byn-fe55} and \dataset[10.17909/zq0c-8t87]{https://doi.org/10.17909/zq0c-8t87}, and are associated with programs GO~\#3293 and DDT~\#9223. D.M. acknowledges generous support from the Leonard and Jane Holmes Bernstein Professorship in Evolutionary Science. 

\end{acknowledgments}

\facilities{JWST (NIRCam, NIRSpec), HST (ACS)}
\software{\msaexp, \eazy, \pros, FSPS, python-fsps, \dynesty, \pysersic}

\appendix
\section{The other members at $z\approx3.74$}\label{app:A}
\begin{figure*}[!ht]
    \centering
    \includegraphics[width=\linewidth]{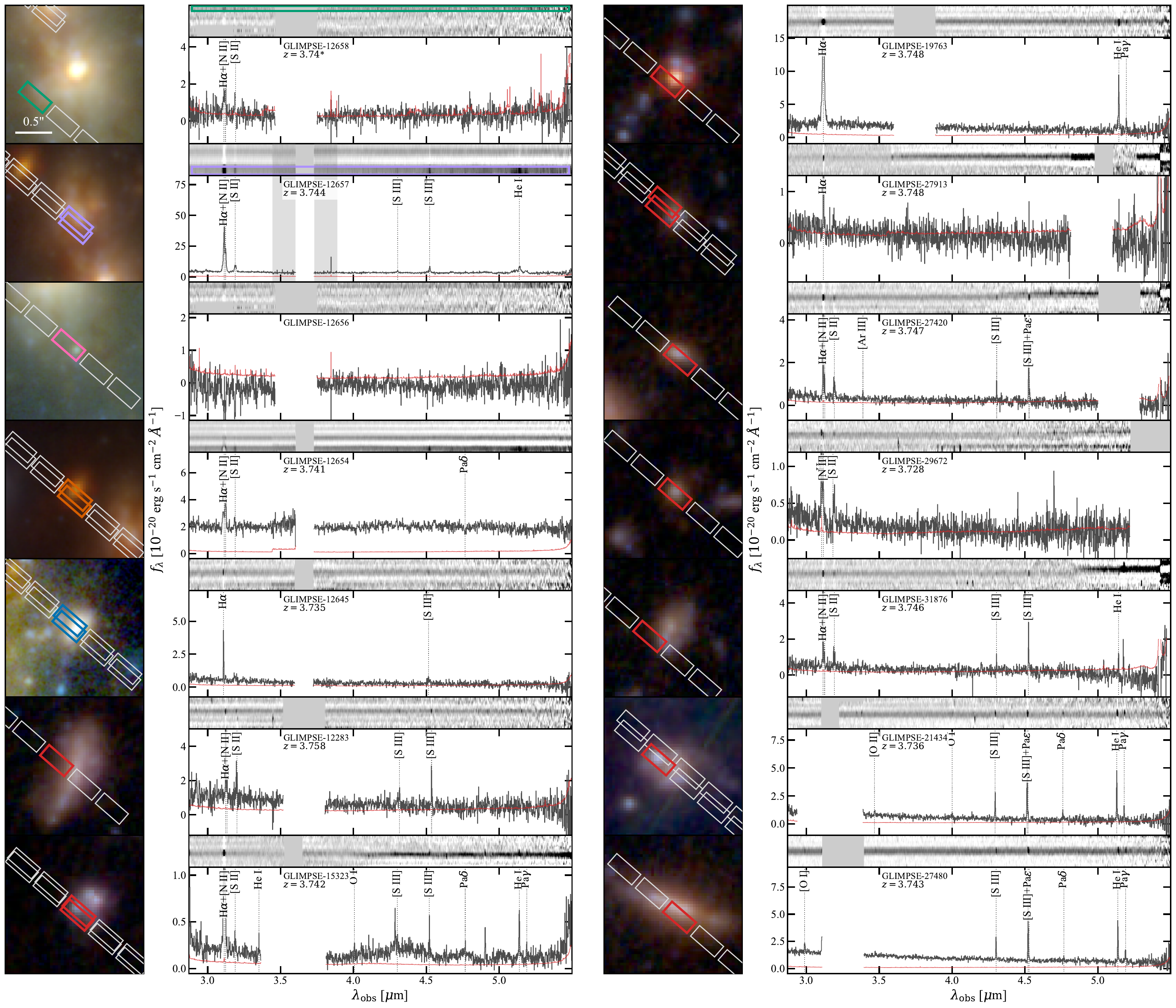}
    \caption{NIRSpec G395M spectra of the 14 galaxies at $z\approx3.74$, ordered by projected distance from GLIMPSE-12658, from the top of the left column to the bottom of the right column. Each row shows a $2''$ RGB stamp with the MSA shutters, the 2D spectrum (top), and the 1D spectrum (bottom) in $f_\lambda$, with the uncertainty in red. The shutter used for each galaxy is in its color for the members of \nickname and in red for the others, and for GLIMPSE-12657 and GLIMPSE-12658, which come from off-center shutters, the box on the 2D spectrum marks the extraction rows. The spectra of GLIMPSE-12657 and GLIMPSE-12658 come from off-center shutters, and the GLIMPSE-12658 spectrum is shutter S5 of the GLIMPSE-12656 slitlet. We highlight the numerous members in what is likely a protocluster with a developing proto-BCG. The asterisk on the redshift of GLIMPSE-12658 marks its tentative value from the shutter $0.66''$ off its center (Section~\ref{subsec:linefits}).}
    \label{fig:spec_2d}
\end{figure*}

The nine other galaxies of the spectroscopic sample (Section~\ref{subsec:sample}) have GLIMPSE-\textit{D} G395M redshifts at $z\approx3.74$ (red circles in Figure~\ref{fig:rgb}). Table~\ref{tab:others} lists all 14, sorted by their projected distance from GLIMPSE-12658, and Figure~\ref{fig:spec_2d} shows their spectra. Only three of the nine lie within 300\,kpc of GLIMPSE-12658, GLIMPSE-12283 at 47\,kpc, GLIMPSE-15323 at 137\,kpc, and GLIMPSE-19763 at 226\,kpc (projected, in the image plane). GLIMPSE-12283 moves at $+1111$\,km\,s$^{-1}$, above the escape velocity of the halo, so it may not be bound to it (Section~\ref{sec:phasespace}). The other six lie 590--1100\,kpc away. The redshifts of the nine come from Gaussian fits to their strongest lines, in the same way as for the members of \nickname (Section~\ref{subsec:linefits}).

\begin{figure}[!ht]
    \centering
    \includegraphics[width=\linewidth]{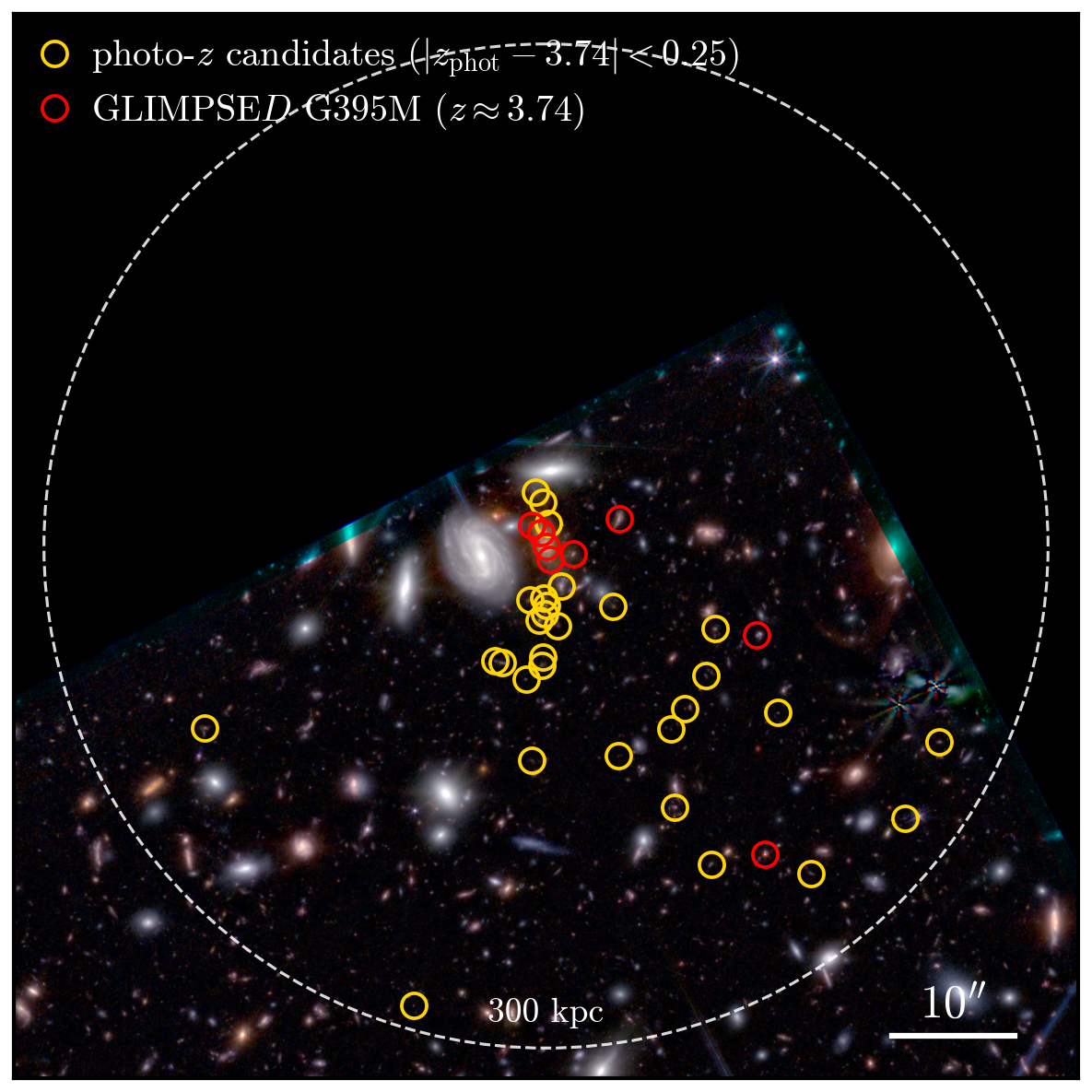}
    \caption{GLIMPSE RGB image (as in Figure~\ref{fig:rgb}) of the 300\,kpc around GLIMPSE-12658 (dashed circle, proper distance in the image plane). Red circles mark the galaxies with G395M redshifts at $z\approx3.74$ (Table~\ref{tab:others}), and yellow circles the photometric candidates with $|z_{\rm phot}-3.74|<0.25$ (Appendix~\ref{app:A}). The black region lies outside the NIRCam coverage. Thirty candidates lie within 300\,kpc and ten within 50\,kpc, so \nickname is likely the heart of a larger protocluster that is still assembling, and spectroscopy of these candidates would reveal the galaxies that will fall into it next.}
    \label{fig:field300}
\end{figure}

Figure~\ref{fig:field300} shows the 300\,kpc around GLIMPSE-12658 with the photometric candidates at the same redshift. We select them from the \eazy fits to the GLIMPSE photometry. The peak, maximum-likelihood, and mean photometric redshifts must all lie within $|z-3.74|<0.25$, the redshift probability inside this window must exceed 0.5, the photometry must be reliable (\texttt{USE\_PHOT=1}), and the F444W S/N must be at least 5. We drop sources within $0.6''$ of a G395M spectrum and sources with a spectroscopic redshift outside $|z-3.74|<0.03$. Thirty candidates lie within 300\,kpc, and ten of them within 50\,kpc of GLIMPSE-12658, so \nickname likely has more members than the five we confirm.

\begin{table*}[!t]
\centering
\caption{The 14 galaxies at $z\approx3.74$ with G395M spectroscopy.}
\label{tab:others}
\begin{tabular*}{\textwidth}{@{\extracolsep{\fill}}lcccc}
\hline\hline
ID & R.A. & Decl. & $z_{\rm spec}$ & $d_{\rm proj}$ \\
 & [deg] & [deg] & & [kpc] \\
\hline
GLIMPSE-12658$^{\rm a}$ & 342.240356 & -44.532070 & $3.740\pm0.001$$^{\rm b}$ & 0.0 \\
GLIMPSE-12657$^{\rm a}$ & 342.240509 & -44.531776 & $3.744\pm0.001$ & 8.2 \\
GLIMPSE-12656$^{\rm a}$ & 342.240234 & -44.532379 & \nodata & 8.5 \\
GLIMPSE-12654$^{\rm a}$ & 342.240814 & -44.531597 & $3.741\pm0.002$ & 15.1 \\
GLIMPSE-12645$^{\rm a}$ & 342.239502 & -44.532249 & $3.735\pm0.001$ & 16.7 \\
GLIMPSE-12283 & 342.238037 & -44.531448 & $3.758\pm0.001$ & 46.5 \\
GLIMPSE-15323 & 342.233643 & -44.534092 & $3.742\pm0.001$ & 136.8 \\
GLIMPSE-19763 & 342.233398 & -44.539059 & $3.748\pm0.001$ & 225.7 \\
GLIMPSE-27913 & 342.253571 & -44.552540 & $3.748\pm0.001$ & 593.3 \\
GLIMPSE-27420 & 342.262665 & -44.551262 & $3.747\pm0.001$ & 656.3 \\
GLIMPSE-29672 & 342.259003 & -44.557751 & $3.728\pm0.001$ & 761.4 \\
GLIMPSE-31876 & 342.263947 & -44.563934 & $3.746\pm0.001$ & 948.7 \\
GLIMPSE-21434 & 342.193054 & -44.548916 & $3.736\pm0.001$ & 992.5 \\
GLIMPSE-27480 & 342.188721 & -44.551605 & $3.743\pm0.001$ & 1097.3 \\
\hline
\end{tabular*}
\begin{minipage}{\textwidth}
\vspace{4pt}\scriptsize
\textbf{Notes.} IDs and positions are from the GLIMPSE v2.1 catalog \citep{atekJWSTsGLIMPSEOverview2025}. $d_{\rm proj}$ is the proper distance from GLIMPSE-12658 in the image plane, sorted from the closest.
$^{\rm a}$\,Member of \nickname.
$^{\rm b}$\,Tentative, from a shutter $0.66''$ off its center (Section~\ref{subsec:linefits}).
\end{minipage}
\end{table*}

\bibliographystyle{aasjournalv7}
\bibliography{main,references}

\end{document}

%% file: coauthors.tex
\author[0000-0001-9002-3502]{Danilo Marchesini}
\affiliation{Department of Physics and Astronomy, Tufts University, 574 Boston Avenue, Suite 304, Medford, MA 02155, USA}
\email{danilo.marchesini@tufts.edu}

\author[0000-0002-0302-2577,sname=Chisholm,gname=John]{John Chisholm}
\affiliation{Department of Astronomy, The University of Texas at Austin, Austin, TX 78712, USA}
\affiliation{Cosmic Frontier Center, The University of Texas at Austin, Austin, TX 78712, USA}
\email{chisholm@austin.utexas.edu}

\author[0000-0002-7570-0824,sname=Atek,gname=Hakim]{Hakim Atek}
\affiliation{Institut d'Astrophysique de Paris, UMR 7095, CNRS, and Sorbonne Universit\'e, 98 bis boulevard Arago, 75014 Paris, France}
\email{hakim.atek@iap.fr}

\author[0000-0001-7201-5066]{Seiji Fujimoto}
\affiliation{David A. Dunlap Department of Astronomy and Astrophysics, \\ University of Toronto, 50 St. George Street, Toronto, Ontario M5S 3H4, Canada}
\affiliation{Dunlap Institute for Astronomy and Astrophysics, 50 St. George Street, Toronto, Ontario M5S 3H4, Canada}
\email{seiji.fujimoto@utoronto.ca}

\author[0000-0003-3997-5705,sname=Naidu,gname=Rohan]{Rohan P.~Naidu}
\affiliation{Institute for Astronomy, University of Hawai\textquoteleft i, 2680 Woodlawn Drive, Honolulu, HI 96822, USA}
\email{rnaidu@hawaii.edu}

\author[0000-0003-2680-005X,sname=Brammer,gname=Gabriel]{Gabriel Brammer}
\affiliation{Cosmic Dawn Center (DAWN), Niels Bohr Institute, University of Copenhagen, Jagtvej 128, K{\o}benhavn N, DK-2200, Denmark}
\email{gabriel.brammer@nbi.ku.dk}

\author[0000-0002-5588-9156,sname=Kokorev,gname=Vasily]{Vasily Kokorev}
\affiliation{Department of Astronomy, The University of Texas at Austin, Austin, TX 78712, USA}
\affiliation{Cosmic Frontier Center, The University of Texas at Austin, Austin, TX 78712, USA}
\email{vasily.kokorev.astro@gmail.com}

\author[0000-0001-6278-032X]{Lukas J. Furtak}
\affiliation{Department of Astronomy, The University of Texas at Austin, Austin, TX 78712, USA}
\affiliation{Cosmic Frontier Center, The University of Texas at Austin, Austin, TX 78712, USA}
\email{furtak@utexas.edu}

\author[0000-0003-4512-8705]{Tiger Yu-Yang Hsiao}
\affiliation{Department of Astronomy, The University of Texas at Austin, Austin, TX 78712, USA}
\affiliation{Cosmic Frontier Center, The University of Texas at Austin, Austin, TX 78712, USA}
\email{tiger.hsiao@utexas.edu}

\author[0000-0002-3475-7648]{Gourav Khullar}
\affiliation{Department of Astronomy, University of Washington, Physics-Astronomy Building, Box 351580, Seattle, WA, 98195-1700, USA}
\affiliation{eScience Institute, University of Washington, Physics-Astronomy Building, Box 351580, Seattle, WA, 98195-1700, USA}
\email{gkhullar@uw.edu}

\author[0000-0002-3897-6856,gname=Damien,sname=Korber]{Damien Korber}
\affiliation{Department of Astronomy, University of Geneva, Chemin Pegasi 51, 1290 Versoix, Switzerland}
\email{damien.korber@unige.ch}

%% file: tables/table1_v2.tex
\begin{table*}
\centering
\caption{Line fits for the members of the system.}
\label{tab:linefits}
\setlength{\tabcolsep}{6pt}
\begin{tabular}{lccccc}
\hline\hline
Line & $z$ & $\Delta v$ & FWHM & Flux & EW$_{\rm rest}$ \\
 & & [km\,s$^{-1}$] & [km\,s$^{-1}$] & [$10^{-18}$] & [\AA] \\
\hline
\multicolumn{6}{l}{\textit{GLIMPSE-12645}} \\
{}H$\alpha$$^{\star}$ & $3.735\pm0.001$ & $0$ & $248\pm25$ & $1.57\pm0.07$ & $62\pm3$ \\
{}[S\,\textsc{iii}]\,9532$^{\dagger}$ & $3.736\pm0.001$ & $+17\pm30$ & $157\pm103$ & $0.23\pm0.07$ & $19\pm6$ \\
\hline
\multicolumn{6}{l}{\textit{GLIMPSE-12654}} \\
{}H$\alpha$$^{\dagger}$ & $3.741\pm0.001$ & $-19\pm109$ & $789\pm64$ & $0.53\pm0.14$ & $5.6\pm1.4$ \\
{}[N\,\textsc{ii}]\,6584 & $3.741\pm0.001$ & $-19\pm109$ & $789\pm64$ & $2.37\pm0.15$ & $25\pm2$ \\
{}[S\,\textsc{ii}]\,6716$^{\dagger}$ & $3.741\pm0.001$ & $-52\pm126$ & $460\pm197$ & $0.43\pm0.12$ & $4.5\pm1.2$ \\
{}Pa$\delta$ (abs.)$^{\star,\dagger}$ & $3.741\pm0.002$ & $0$ & $892\pm245$ & \nodata & $-8.3\pm2.0$ \\
{}Na\,\textsc{i}\,D (abs.)$^{\rm c}$ & $3.746\pm0.002$ & $+295\pm145$ & $800^{\rm b}\pm254$ & \nodata & $-17\pm4$ \\
\hline
\multicolumn{6}{l}{\textit{GLIMPSE-12657}} \\
{}H$\alpha$ & $3.742\pm0.001$ & $-141\pm21$ & $499\pm43$ & $18.85\pm2.52$ & $103\pm14$ \\
{}H$\alpha$ (broad) & $3.744\pm0.001$ & $-15\pm39$ & $2152\pm126$ & $34.69\pm4.22$ & $189\pm23$ \\
{}[N\,\textsc{ii}]\,6584$^{\dagger}$ & $3.742\pm0.001$ & $-128\pm27$ & $409\pm67$ & $6.64\pm1.46$ & $36\pm8$ \\
{}[S\,\textsc{ii}]\,6716$^{\dagger}$ & $3.741\pm0.001$ & $-171\pm79$ & $800^{\rm b}\pm112$ & $3.59\pm0.74$ & $20\pm4$ \\
{}[S\,\textsc{ii}]\,6731 & $3.741\pm0.001$ & $-171\pm79$ & $800^{\rm b}\pm112$ & $4.27\pm0.79$ & $23\pm4$ \\
{}[S\,\textsc{iii}]\,9069 & $3.744\pm0.001$ & $-8\pm52$ & $525\pm126$ & $1.48\pm0.27$ & $9.5\pm1.7$ \\
{}[S\,\textsc{iii}]\,9532$^{\star}$ & $3.744\pm0.001$ & $0$ & $565\pm48$ & $4.78\pm0.32$ & $31\pm2$ \\
{}He\,\textsc{i}\,10830 & $3.744\pm0.001$ & $-8\pm62$ & $800^{\rm b}\pm159$ & $5.24\pm1.05$ & $35\pm7$ \\
{}He\,\textsc{i} (broad) & $3.729\pm0.003$ & $-955\pm169$ & $3990\pm348$ & $15.80\pm1.53$ & $106\pm10$ \\
{}Pa$\gamma$ & \nodata & \nodata & \nodata & $<6.04$ & \nodata \\
{}Pa$\gamma$ (broad) & \nodata & \nodata & \nodata & $<6.96$ & \nodata \\
\hline
\multicolumn{6}{l}{\textit{GLIMPSE-12658$^{\rm h}$}} \\
{}H$\alpha$$^{\star,\dagger}$ & $3.740\pm0.001$ & $0$ & $178\pm170$ & $0.63\pm0.17$ & $31\pm8$ \\
{}[N\,\textsc{ii}]\,6584 & $3.740\pm0.001$ & $+21\pm64$ & $712\pm130$ & $1.79\pm0.25$ & $87\pm14$ \\
{}[S\,\textsc{ii}]\,6716$^{\dagger}$ & $3.745\pm0.001$ & $+299\pm93$ & $455\pm217$ & $0.76\pm0.25$ & $39\pm13$ \\
\hline
\end{tabular}
\begin{minipage}{\textwidth}
\vspace{4pt}
\textbf{Notes.} G395M line-spread function with $R\times1.6$. Fluxes in $10^{-18}$\,erg\,s$^{-1}$\,cm$^{-2}$ are observed (not corrected for $\mu=1.51-1.52$ or dust), FWHMs are intrinsic, and uncertainties are $1\sigma$, with redshift uncertainties below 0.001 given as 0.001. $^\dagger$\,Tentative ($3\leq{\rm S/N}<5$). All other listed lines have S/N\,$\geq5$, and for S/N\,$<3$ we give $3\sigma$ upper limits on the flux. The lines of each doublet share $z$ and FWHM. [N\,\textsc{ii}]\,6548 (fixed at 1/3 of 6584) is not listed, and Na\,\textsc{i}\,D is the total of both lines (optical depths fixed at 2:1). Absorption lines are fitted with a Gaussian optical depth, $F=F_{\rm int}\,e^{-\tau}$; their FWHM is that of $\tau(v)$. \chg For absorption lines we quote only the rest-frame EW, since a negative line flux has no direct physical meaning. In GLIMPSE-12654, [N\,\textsc{ii}] shares the $z$ and FWHM of H$\alpha$. EW$_{\rm rest}$ is measured against the fitted continuum, and negative EWs denote absorption. $\star$ marks the line that sets the systemic redshift of each galaxy (GLIMPSE-12645 H$\alpha$, 12654 Pa$\delta$ absorption, 12657 [S\,\textsc{iii}]\,9532, 12658 H$\alpha$). $\Delta v=c\,(z-z_{\rm sys})/(1+z_{\rm sys})$ is the offset from that line, with both $z$ errors added in quadrature, and is 0 for the systemic line. The FWHM bounds are 100--800\,km\,s$^{-1}$ for narrow, 800--5000 for broad, and 100--2500 for absorption components (100--800 for Na\,\textsc{i}\,D).
$^{\rm b}$\,At a bound of the FWHM range.
\chg $^{\rm c}$\,Tentative despite S/N$\,=5.3$, because the doublet lies at 2.80\,$\mu$m, near the blue limit of the G395M coverage, where the noise rises steeply.
$^{\rm h}$\,Measured in a shutter $0.66''$ (4.8\,kpc) from the center of GLIMPSE-12658. The BIC prefers a narrow-only fit ($\Delta{\rm BIC}=15.3$).
\end{minipage}
\end{table*}

%% file: tables/table2_v2.tex
\begin{table*}[p]
\centering
\caption{Prospector SED-modeling results for the members of the system.}
\label{tab:sed}
\setlength{\tabcolsep}{2.2pt}
\renewcommand{\arraystretch}{1.5}
\begin{tabular}{lccccccccccc}
\hline\hline
GLIMPSE- & $z$ & $\log M_\star/M_\odot$ & SFR$_{10}$ & SFR$_{100}$ & $\log\,$sSFR$_{10}$ & $A_V$ & $\log Z_\star/Z_\odot$ & $t_{50}$ & $t_{90}$ & $\Delta t$ & Balmer \\
 & & & [$M_\odot$\,yr$^{-1}$] & [$M_\odot$\,yr$^{-1}$] & [yr$^{-1}$] & [mag] & & [Gyr] & [Gyr] & [Gyr] & break$^{\rm b}$ \\
\hline
12645$^{\rm a}$ & 3.735 & $9.16^{+0.10}_{-0.14}$ & $0.70^{+0.34}_{-0.26}$ & $2.54^{+1.06}_{-1.35}$ & $-9.31^{+0.12}_{-0.12}$ & $0.43^{+0.22}_{-0.35}$ & $-1.53^{+0.49}_{-0.29}$ & $0.65^{+0.21}_{-0.19}$ & $0.09^{+0.03}_{-0.02}$ & $0.56^{+0.20}_{-0.20}$ & $2.53^{+0.19}_{-0.16}$ \\
12654$^{\rm a}$ & 3.741 & $10.35^{+0.03}_{-0.02}$ & $1.47^{+1.73}_{-0.77}$ & $9.9^{+2.8}_{-4.1}$ & $-10.19^{+0.33}_{-0.34}$ & $1.92^{+0.05}_{-0.06}$ & $0.14^{+0.04}_{-0.07}$ & $0.52^{+0.12}_{-0.09}$ & $0.16^{+0.01}_{-0.01}$ & $0.36^{+0.12}_{-0.09}$ & $3.67^{+0.15}_{-0.19}$ \\
12656 & 3.74$^{\rm c}$ & $9.23^{+0.10}_{-0.09}$ & $0.57^{+1.35}_{-0.44}$ & $1.17^{+1.42}_{-0.66}$ & $-9.48^{+0.48}_{-0.62}$ & $0.27^{+0.46}_{-0.17}$ & $-1.25^{+0.43}_{-0.44}$ & $0.63^{+0.38}_{-0.35}$ & $0.17^{+0.13}_{-0.07}$ & $0.46^{+0.27}_{-0.29}$ & $2.01^{+0.30}_{-0.40}$ \\
12657$^{\rm a}$ & 3.744 & $10.27^{+0.10}_{-0.09}$ & $53.7^{+7.6}_{-14.2}$ & $38.2^{+7.2}_{-4.8}$ & $-8.53^{+0.14}_{-0.24}$ & $1.11^{+0.16}_{-0.09}$ & $0.17^{+0.02}_{-0.04}$ & $0.45^{+0.18}_{-0.14}$ & $0.07^{+0.03}_{-0.03}$ & $0.38^{+0.16}_{-0.12}$ & $1.94^{+0.21}_{-0.09}$ \\
12658 & 3.74$^{\rm d}$ & $11.03^{+0.25}_{-0.25}$ & $192^{+1037}_{-147}$ & $369^{+742}_{-182}$ & $-8.67^{+0.53}_{-0.69}$ & $1.16^{+0.78}_{-0.54}$ & $-0.22^{+0.29}_{-1.65}$ & $0.17^{+0.39}_{-0.07}$ & $0.04^{+0.03}_{-0.02}$ & $0.11^{+0.35}_{-0.04}$ & $1.47^{+0.50}_{-0.49}$ \\
\hline
\end{tabular}
\begin{minipage}{\textwidth}
\vspace{4pt}
\textbf{Notes.} Posterior medians with 16th--84th percentile ranges. Stellar masses and SFRs are corrected for lensing magnification ($\mu=1.5$). The stellar mass is the surviving mass. SFR$_{10}$ and SFR$_{100}$ are the mean SFRs over the last 10 and 100\,Myr. $A_V$ is the diffuse-dust attenuation. $t_{50}$ and $t_{90}$ are the lookback times from the epoch of observation at which 50\% and 90\% of the stellar mass had formed, and $\Delta t=t_{50}-t_{90}$, computed per draw.
$^{\rm a}$\,Fit to the G395M spectrum and photometry together.
$^{\rm b}$\,Ratio of the average $f_\nu$ in 4160--4290\,\AA\ to that in 3500--3630\,\AA\ (rest frame), the windows of \citet{roberts-borsani_between_2024}, measured on the best-fit model because G395M does not cover them at $z=3.74$.
$^{\rm c}$\,Photometry only, with the redshift fixed to $z=3.74$, the redshift of the system.
$^{\rm d}$\,Photometry only, with the redshift fixed to $z=3.74$, its tentative spectroscopic redshift from a shutter $0.66''$ off its center (Section~\ref{subsec:linefits}).
\end{minipage}
\end{table*}